# Evaluation of Helium Cryogenic Plant Integration for Future Quantum Computing Facilities: An Efficiency Analysis and Cost Assessment

**Grzegorz Lukasz Tatkowski**[a,b], **Matthew Dubiel**[b], **Matthew Ian Hollister**[c], **David Kendellen**[d], **Benjamin Alldritt**[e], **Yao Lu**[b], **Yannis Pandiscas** [b], **Benjamin Hansen**[b], **Akshay Murthy**[b], **Richard Stanek**[b,g], **Anna Grassellino**[b], **Sam Posen**[b] , **Mark Fredric Rosa**[d,f]

[a] Corresponding author

[b] Fermi National Accelerator Laboratory, PO Box 500, Batavia IL USA 60510-5011
[c] IBM T.J. Watson Research Center, 1001 Kitchawan Road, Route 134, Yorktown Heights, NY USA 10598
[d] Maybell Quantum Industries, 3821 Steele St, Suite 1411, Denver, CO USA 80205
[e] Bluefors Oy, Arinatie 10, 00370 Helsinki, Finland
[f] Space Resources Program, Colorado School of Mines, 1500 Illinois St, Golden, CO 80401
[g] Retired

E-mail: gtatkows@fnal.gov

**Abstract:** As efforts to realize large-scale fault-tolerant universal quantum computers continue, significant challenges are emerging pertaining to low temperature cryogenic infrastructure. In particular, precooling of $^3He/^4He$ dilution refrigerators to liquid helium temperatures using present cryocooler technology appears increasingly unattractive as superconducting qubit-based quantum computing facilities continue to scale. These limitations are examined here, and the use of widely demonstrated and commercially available helium cryogenic plant technology as an alternative to conventional cryocooler-based precooling is evaluated.

## 1. Introduction

The development of quantum computing has progressed on a plethora of qubit modalities, each with different strengths and challenges and each requiring varying degrees of reliance on cryogenic infrastructure. Superconducting qubits constitute one of several leading quantum-computing modalities, alongside trapped-ion and neutral-atom systems, and offer exceptionally fast gate operations [1]. Further, significant investments in superconducting qubits have been made by several industry leaders, including IBM, Google, and Rigetti [2–4].

Generally, superconducting qubits are operated at temperatures on the order of tens of millikelvin [1], far below the superconducting transition temperatures of their constituent materials, to suppress thermal excitation and other thermally activated error mechanisms that degrade qubit performance [1]. To date, such temperatures have been achieved primarily with commercially available $^3He/^4He$ dilution refrigerators[2] [8].

[1] Other qubit modalities are also operated at millikelvin temperatures including trapped ion, neutral atom and topological [5,6]. However, the required cooling power(s) at millikelvin temperatures can vary significantly between these modalities.

Even at millikelvin temperatures, the energy relaxation and dephasing errors in the physical qubits still limit the performance of a superconducting quantum processing unit [9]. Therefore, quantum error correction is necessary as it attempts to addresses this limitation by encoding logical information across multiple physical qubits and repeatedly measuring error syndromes, allowing physical errors to be detected and corrected [10]. However, the overhead associated with quantum error correction is substantial, with a single logical qubit potentially requiring tens to hundreds of physical qubits [10]. Consequently, the number of physical qubits required for a large-scale fault-tolerant quantum computer can rapidly increase into the hundreds of thousands or millions, placing significant demands on the underlying cryogenic infrastructure.

This work will examine the scaling limitations of current dilution refrigerator technology and the potential advantages of integrating dilution refrigerators with a centralized helium cryogenic plant for future large-scale, fault-tolerant quantum computing implementations. First, the thermodynamic efficiency of cryocoolers deployed in present-day dilution refrigerators will be compared with that of commercially available liquid helium cryogenic plants. The cooling power requirements and economics of centralized liquid helium cryogenic plants and distributed cryocoolers will then be evaluated, with the resulting costs compared at two example quantum computing facility scales in Table 5. The analysis will then examine the operational availability of liquid helium cryogenic plants and discuss considerations for achieving uptimes comparable to today’s conventional enterprise data centers. Finally, Figure 3 will combine the preceding information and will quantify breakeven points for single and redundant liquid helium cryogenic plant configurations relative to the equivalent network of distributed cryocoolers. These breakeven points are dependent on assumptions made throughout this work and are intended to provide a basis for evaluating, rather than prescribing, a cryogenic architecture for any specific implementation.

## 2. Background, Requirements and Technology Descriptions

First proposed in 1951 [11], dilution refrigerators are modern-day sub-Kelvin workhorses [12], capable of producing continuous and relatively high cooling powers at milli-Kelvin temperatures [13,14]. Their evolution occurred over three generations[3] [12], starting with “wet” dilution refrigerators, which were first commercially realized by Oxford Instruments between 1965 and 1967 [15,16]. Such “wet” dilution refrigerators predominantly utilized open-loop precooling stages, where users needed to manually fill small internal Dewars with liquid nitrogen and liquid helium. This led to a cumbersome user experience and led to high operational overhead and safety complexity [17], amongst other things. The use of “wet” precooling persisted through the first and second generations of dilution refrigerator development[4] and continued into the 1990s, when the third generation [12] of dilution refrigerator evolution began, the so-called “cryogen-free” era. Early dilution refrigerator variants of the the third generation tended to rely on Gifford-McMahon (GM) cryocoolers for precooling (e.g., [18–20]), however by 2002 [21], such dilution refrigerators began increasingly relying on two-stage pulse tube cryocoolers for precooling their highest-temperature stages[5]. These two-stage pulse tube cryocoolers largely solved the aforementioned operational challenges from the “wet” era of dilution refrigeration. In addition, they also alleviated some of the reliability and vibration transmission[6] challenges encountered in the experimental dilution refrigerator implementations of the early-1990s, which utilized GM cryocooler precooling.

[2] Other cooling paradigms with comparable mK cooling power exist, such as continuous adiabatic demagnetization refrigerators [7], although to-date, none have been widely demonstrated in quantum computing applications.

[3] Reference [12] uses the word “stage” to describe what is herein referred to as “generation” – the authors of this work chose not to use the wording of [12] so that confusion with the thermal stages of the dilution refrigerator itself was minimized.

While precooling with pulse tube cryocoolers has proved highly successful for the laboratory-scale setups of third-generation[3] [12] dilution refrigerators, it appears that a new, fourth generation of dilution refrigerator evolution, driven by the needs of the quantum computing industry, is needed to support the projected cooling demands of future large-scale fault-tolerant universal quantum computers. The absence of subsequent large-scale dilution refrigerators comparable to IBM’s Goldeneye [24] and the proposed Fermilab Colossus platform [25], in addition to recent industry announcements [26–32], suggests a shift toward smaller, more modular dilution refrigerator architectures for future fourth generation dilution refrigerators. Such fourth-generation refrigerators, when coupled together, may be able to accommodate the previously unseen higher heat loads associated with future quantum computers[7] [8]. Because of such heat loads, fourth generation dilution refrigerators may also require alternate precooling schemes to improve overall system efficiency (by even an order of magnitude) and reduce electrical power consumption compared to third generation dilution refrigerators utilizing pulse tube cryocoolers[8].

---

[4] Per [12], the first generation[3] of dilution refrigerator evolution occurred throughout the 1960s and 1970s. This generation brought technology realization, development and some commercialization. The second generation of dilution refrigerator evolution occurred in the 1980s and 1990s. This generation was characterized by the maturation of dilution refrigerator technology into designs which were standardized and commercially available. Additionally, this generation featured the availability of highly customized dilution refrigerator systems for specialized research applications.

[5] Modern, so-called “dry” dilution refrigerators generally have five cooling stages. The three lowest-temperature stages are referred to collectively as the “dilution core” or “dilution unit.” They typically operate at temperatures near 800, 120 and 20 mK, and are oftentimes referred to as the “still,” “intermediate cold plate” and “mixing chamber” stages of a dilution refrigerator, respectively. The two highest temperature stages of modern “dry” dilution refrigerators are known as the “PT1” and “PT2” stages and tend to operate near 45 and 3 K, respectively. “Wet” dilution refrigerators on the other hand do not use cryocoolers for precooling, rather, liquid helium and oftentimes liquid nitrogen as well. Further, “wet” dilution refrigerators commonly feature a “1 K ‘pot’” between their 4-K (nominally) stage and their still stage.

[6] Vibration transmission is generally undesirable as it can be converted into electrical noise through the motion of cryogenic wiring and can be coupled mechanically to the environment surrounding the quantum processing unit. Additionally, pulse tube cryocooler-induced vibrations have been observed producing dephasing issues with qubits and their associated memory resonators, leading to correlated errors in multi-qubit systems. This represents further complications for quantum error correction [22,23].

[7] Another example of a possible fourth-generation dilution refrigerators comes from Rigetti [33,34], however, as of the time of writing, it was not clear if Rigetti’s new cryostat architectures were to be small and modular; it was only clear that high cooling power was desired at two temperature ranges, 20 mK and 4 K.

[8] Note that potentially higher cooling power/higher efficiency combination Turbo-Brayton/Stirling cycle cryocoolers are being discussed [35] for quantum computing applications, however, no such cryocooler technology suitable for precooling fourth generation dilution refrigerators appears to currently exist on the market.

## 3. Efficiency Analysis

A typical cryocooler found in modern dilution refrigerators is the Cryomech PT425-RM which requires 13.0 kW of input power at 60 Hz to produce 50 W of cooling power at 45 K on its first stage while simultaneously supplying 2.35 W of cooling power at 4.2 K on its second stage [36]. Scaling these numbers to an equivalent Coefficient of Performance (COP) at 4.5 K per [37] (without taking into consideration any intermediate stage cooling powers and assuming the high temperature heat sink is at 300 K), an inverse of the combined COP’s of both stages of 1,902 W/W is obtained[9], which is approximately 3.45% of the Carnot limit[10]. Other cryocoolers are similarly analyzed in Table 1, including a recent example of a pulse tube cryocooler suitable for modern dilution refrigerators developed at the Cryogenic Center of Hangzhou City University [39], two [40,41] of the highest reported Figure of Merit cryocoolers suitable for modern dilution refrigerators as identified in a 2025 survey of pulse tube cryocoolers [42] and three commercially available GM cryocoolers [43–45]. Note that other 4-K cryocooler technologies exist, however, the only technology with wide deployment in modern dilution refrigerator systems is the pulse tube cryocooler due to its decreased mechanical complexity at low temperatures (resulting in generally lower vibration levels and decreased maintenance requirements) and its relatively compact envelope.

| Cryocooler | First stage | | Second stage | | Input power [kW] | Equivalent[9] 4.5 K $\left(\frac{1}{COP}\right)$ | Percent Carnot[9] |
|---|---|---|---|---|---|---|---|
| | Temperature [K] | Cooling power [W] | Temperature [K] | Cooling power [W] | | | |
| ARS DE-210S [45] | 47.5 | 30 | 4.2 | 1.1 | 7.7 | 2,134 | 3.08 |
| Cryomech PT425-RM [36] | 45 | 50 | 4.2 | 2.35 | 13.0 | 1,902 | 3.45 |
| Reference [39] | 45 | 53.5 | 4.2 | 2.1 | 11.1 | 1,616 | 4.06 |
| Reference [40] with F-70 compressor [43] | 41.8 | 35 | 4.05 | 0.9 | 6.6 | 1,537 | 4.27 |
| SHI RJT-100 4 K GM-JT [44] | N/A | N/A | 4.2 | 9.0 | 14.1 | 1,461 | 4.50 |
| Reference [41] | 44.8 | 50 | 4.19 | 1.2 | 7.2 | 1,279 | 5.13 |
| SHI RDE-418D4 with F-50 compressor [43] | 50 | 50 | 4.2 | 2.0 | 7.5 | 1,260 | 5.21 |

Table 1: Efficiency comparison of modern cryocoolers with cooling powers suitable for dilution refrigerators.

As seen in Table 1, the efficiency of present commercially available 4-K cryocoolers suitable for dilution refrigerator systems does not exceed 5.5% of the Carnot efficiency (or an inverse COP around 1,194 )[9]. Also of note is that, as of 2025, GM-type pulse tube cryocoolers have shown little improvement in efficiency at liquid helium temperatures over the past thirty years per [42].

With the efficiency of present commercially available 4-K cryocoolers suitable for dilution refrigerator platforms established, the efficiency of “standardized” small to mid-sized commercially available helium cryogenic plants with turbine expanders not using liquid nitrogen precooling is now analyzed[11]. Air Liquide Advanced Technologies offers several examples within its “Helial” range of liquefiers and refrigerators, with refrigerator cooling powers ranging from 100 to 1,000 W at 4.5 K. These refrigerators require between 45 and 315 kW of input power [47], thus, when utilizing the methodology of [37] again, a range of inverse COP’s ranging from 315 to 450 is obtained[9,12]. Similarly, Linde Kryotechnik AG offers a range of helium cryogenics plants within their “L” family with cooling powers ranging from 130 to 640 W at 4.4 K. Such refrigerators require input powers varying from 75 to 250 kW [48–50], which corresponds to equivalent inverse COP’s at 4.5 K ranging from 351 to 564 [37][9]. Both of these offerings exceed the efficiency estimates[9] of [38,51] for modern (constructed after 1997) helium cryogenics plants not utilizing liquid nitrogen precooling and having refrigeration capacities exceeding 100 W. These estimates are represented visually in Figure 1, where the calculated efficiencies of actual cryogenic plants [47–50] is compared against the approximations of [38] and [51][9]. Additionally, regression equations for the cryogenic plants of [47–50] are shown[13] alongside the approximations of [38] and [51][9].

[9] The power required for cooling water for the cryocooler compressors was not considered in this calculation, nor will it be in similar calculations performed herein.

[10] This efficiency is in reasonable agreement with the projections of [38], where a “small 4.2 K cooler” with an overall equivalent 4.5 K cooling power equal to that of a Cryomech PT425-RM is forecasted to have an efficiency of 3.87% of the Carnot limit.

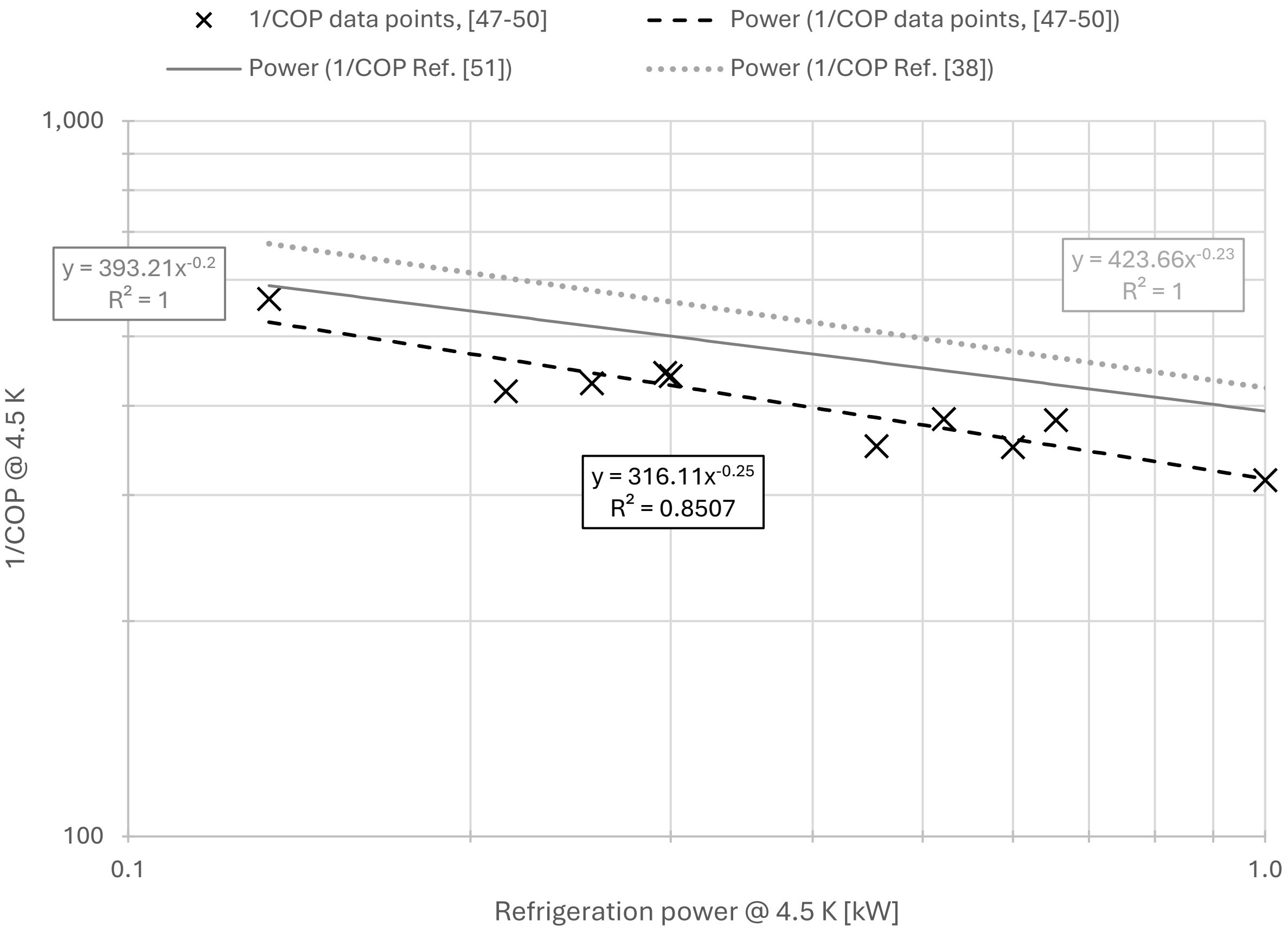

[11] Such plants are assumed herein as operating on the modified Claude cycle or variations thereof [46].

[12] Note, units with the greatest cooling capacity have the greatest efficiency.

[13] Regression equations for reference [47–50] “standard” liquid helium cryogenic plants diverge from present state-of-the-art [52–55] above 2.5 kW of equivalent refrigeration power at 4.5 K.

Figure 1: Comparing cryogenic plant efficiency correlations to deduced performance of commercially available cryogenic plants[9].

As indicated in Figure 1, no commercially available “standard” helium cryogenic plant[14] analyzed here [47–50] has an equivalent inverse COP at 4.5 K greater than 570. Further, these “standard” helium cryogenic plants are between 3.4 and 6.0 times more efficient than that the Cryomech PT-425RM [36,37]. Going forward, it will be assumed that present state-of-the-art 4.5 K helium cryogenic plants have equivalent inverse COP’s equal to 250 at 4.5 K[9], consistent with [52–57].

## 4. The Case for Alternate 4 K Cooling Strategies for Quantum Computing Facilities

Cooling requirements for quantum computers vary significantly with modality, manufacturer and architecture. For example, a Bluefors XLD1000 dilution refrigerator was used to house a 5 physical qubit QuantWare Soprano processor in [58] whereas IBM used this same model dilution refrigerator to house its 433 physical qubit Osprey processor[15] [60]. In general, however, manufacturers rarely disclose the specific cooling requirements of their quantum processors. Therefore, inferences and reasonable assumptions must be made to deduce the cooling requirements of present quantum computers, more specifically the precooling requirements at the higher-temperature stages of their associated dilution refrigerators; such estimates are presented in Table 2. To obtain the equivalent 4.5 K heat loads, Equation (1) was used[16], where $Q_{equiv.Carnot}$ is the equivalent Carnot-scaled heat load at temperature $T_{ref}$ (here, 4.5 K), $n$ is the quantity of temperatures $T_i$ with a corresponding non-zero heat load, $Q_i$, and finally $T_{amb}$ is the high temperature heat sink temperature (here, 300 K).

$$Q_{equiv.Carnot} = \sum_{i=1}^{n} Q_i \cdot \left(\frac{T_{ref}}{T_{amb} - T_{ref}}\right) \cdot \left(\frac{T_{amb} - T_i}{T_i}\right) \tag{1}$$

The heat loads driving the cooling requirements of Table 2 may originate from thermal conduction along cables, cable resistance heating, attenuators [8,62], cryogenic CMOS [63,64], dilution refrigerator structural components and other sources.

| Cryogenic system | 4.5 K cooling requirement per physical qubit [mW/qubit] | Higher temperature precooling stage(s) cooling requirement per physical qubit | Notes |
| --- | --- | --- | --- |

[14] It needs to be stated that “standard” commercially available helium cryogenic plants will most likely not be the technology utilized to precool dilution refrigerators to near 4.5 K for future quantum computing facilities. Rather, custom helium cryogenic plant implementations, with cooling performance and operational characteristics tailored to the requirements of their interconnected dilution refrigerators, any other auxiliary cooling stages therein, and other application-specific needs, will likely need to be developed on an end-user-specific basis.

[15] Note that higher qubit count does not necessarily imply better performance [59].

[16] Equation (1) uses the ideal Carnot refrigeration performance as a common basis for comparing cooling loads at different temperature levels. However, actual refrigerators achieve varying percentages of Carnot efficiency, which generally increases with temperature [61]. To account for these differences when scaling heat loads to a reference temperature, each term in the summation of Equation (1) would need to be multiplied by $\eta_{ref}/\eta_i$, where $\eta_{ref}$ is the percentage of Carnot efficiency achieved by the actual liquid helium cryogenic plant at temperature $T_{ref}$ and $\eta_i$ is the percentage of Carnot efficiency achieved by the actual liquid helium cryogenic plant at temperature $T_i$.

| | | [mW/qubit @ 4.5 K equiv.[17]] | |
| --- | --- | --- | --- |
| IBM Heron r1 | 14.8 | 22.3 | See footnote 18 |
| IBM cryo-CMOS [63] | 30.7 | N/A | See footnote 19 |
| SC-086/50-SCN-CN semi-rigid coaxial cables within Bluefors XLD1000 dilution refrigerator | 4.5 | 14.8 | See footnote 20 |
| “Large” cooling power system with 2-3 pulse tube cryocoolers and an electronics control stage | 3.0 | 10.4 | See footnote 21 |
| Bluefors XLD400 with 50 qubits | 2.7 | 10.9 | See footnote 22 |
| $^3He$ condensing heat load estimate | 3.1 | N/A | See footnote 23 |

[17] Heat loads scaled to 4.5 K with [37].

[18] In 2023, IBM unveiled its Heron r1 processor with 133 physical qubits. Three of these processors are housed within IBM’s System Two [65], which utilizes a Bluefors Oy KIDE dilution refrigerator [24] having approximately 4.5 [66] to 6.0 [67,68] W of cooling power at 4 K (taken here as 5.9 W of cooling power at 4.5 K [37]) and 90 W of cooling power at 40 K [68]. Further, it was assumed that the 399 physical qubits of the Heron r1 require the full KIDE cooling power available at 4.5 and 40 K.

[19] In [63], an estimated total power dissipation per control channel at 4 K of 27.3 mW per physical qubit was given, which scales to 30.7 mW per physical qubit at 4.5 K with [37]. This is higher than the “optimistic” 5 mW per physical qubit at 4 K number given in [64] for cryo-CMOS (which scales to 5.6 mW per physical qubit at 4.5 K [37]).

[20] Per [62], the theoretical limit of a system utilizing a Bluefors XLD1000-SL dilution refrigerator with two Cryomech PT420 cryocoolers and Bluefors High-Density Wiring (HDW) is approximately 200 physical qubits (consistent with [8,69,70] which note that a single modern dilution refrigerator can accommodate on the order of hundreds or low thousands of physical qubits). Further, [62] estimates roughly 0.7 W of cooling power is available near 3.5 K and 30 W of cooling power is available near 40 K in the aforementioned Bluefors XLD1000-SL dilution refrigerator.

[21] Reference [69] assumes that a system with 1,000 physical qubits could require, at minimum, 3 W of cooling power at 4.5 K (if each channel has a heat load of 1.0 mW per channel and 3 to 4 channels are required per physical qubit). For the higher temperature precooling stages, firstly, [69] assumes an independent electronics control stage operating between 4 and 20 K, which requires between 30 and 40 W of cooling power (here, the independent electronics control stage cooling requirement will assumed as being 40 W at 20 K). Secondly, [69] gives an additional 25 W cooling requirement near 50 K (at the first cryocooler precooling stage). Both of these higher temperature precooling stages are accounted for in the third column of Table 2.

[22] In [8], Figure 10 gives the predicted and active heat loads for the operation of a 50 qubit processor with individual drive and control, normalized to measured cooling powers of a Bluefors XLD400 dilution refrigerator. This information is used and scaled with [37] to obtain the data presented in Table 2.

[23] Most third-generation dilution refrigerators utilize the “free” cooling power available in the second stage regenerator(s) of their pulse tube cryocooler(s) [71–74] to precool the dilution refrigerator’s helium mixture as it progresses from room-temperature gas handling equipment towards its dilution core (a reference schematic can be found in [71], amongst others). If pulse tube cryocoolers are omitted in future fourth-generation dilution refrigerators, this “free” cooling power will no longer be available. An estimate of the additional heat load on the final precooling stage of a fourth-generation dilution refrigerators not utilizing such “free” cooling power can be made if a mixture flow rate (assumed here to be pure $^3He$) of 0.5 mmol/sec is assumed (consistent with medium-scale third-generation dilution refrigerators [75–79]) as well as a 500 mbar

| | | | |
| --- | --- | --- | --- |
| Average | 11.2 | 14.6 | N/A |
| Standard deviation | 12.0 | 5.5 | N/A |

Table 2: Estimates of cooling requirements for present quantum computers.

Conglomerating the information of Table 2, the cooling requirements of a small, fully fault-tolerant quantum computer[24], such as IBM’s future Blue Jay[25] can be projected. Summing the previously calculated averaged 4.5 K equivalent heat loads yields a 4.5 K cooling requirement of 28.9 mW per physical qubit. If this number is used, an estimate of 2,900 W of equivalent 4.5 K cooling power is obtained for the Blue Jay. Such a cooling requirement would require 425 Cryomech PT425-RM cryocoolers [36,37]. Note that this result represents 4.5 K cooling requirements per physical qubit of present quantum computers and such figures are expected to decrease by approximately an order of magnitude in future million-qubit-scale quantum computers [82].

Making the transition from third generation[3] dilution refrigerators to fourth generation dilution refrigerators precooled by liquid helium cryogenic plants is not without challenges. Drop-in replacement modules for cryocoolers found in modern third generation [12] dilution refrigerators have been designed [83], manufactured and tested at Fermilab [84]. Such drop-in replacements are, however, suboptimal for true fourth generation dilution refrigerators as there appears to be no compelling reason to constrain the precooling infrastructure of fourth generation dilution refrigerators to the envelope of the cryocoolers found in third generation dilution refrigerators. Further, fourth-generation dilution refrigerators themselves may require some reimagining to accommodate higher final precooling stage temperatures, assuming fourth-generation dilution refrigerators avoid the additional capital costs, operational burdens and increased inefficiencies[26] of running liquid helium cryogenic plants sub-atmospherically [85].

Compared to 4.5 K helium cryogenic plants, cryocoolers found on third generation[3] dilution refrigerators will achieve temperatures below 2.8 K when not subject to external heat loads [36,86]. Installed in third generation dilution refrigerators, such cryocoolers commonly provide final dilution refrigerator precooling stage temperatures near 3.0 K [8,62,87–89]. To resolve the issues caused by the higher final precooling stage temperatures in future fourth generation dilution refrigerators, the internal so-called Joule-Thomson heat exchanger, located between the final precooling stage and the dilution refrigerator’s still, may need to be redesigned to prevent increased thermal loading of the dilution core[27]. If not done, the base-temperature performance of future fourth-generation

---

condensing pressure [16]. Under such conditions, the final precooling stage heat load increases nearly eightfold, or by roughly 0.42 W (the following assumptions were made: a. The dilution refrigerator precooler has two thermal stages; the higher temperature stage is at 50 K and the final precooling stage is at 4.5 K and b. the cryocooler second stage regenerator heat exchanger being removed had an outlet temperature of 10 K.). To obtain the heat load per physical qubit in Table 2, IBM’s Heron r1 processor housed within a Bluefors Oy KIDE dilution refrigerator was once again used (see footnote 18 for further details).

[24] As defined in [80], a “small” fully fault-tolerant quantum computer contains 2,000 logical qubits with a ratio of 1,000 physical qubits per logical qubit and a target logical error rate of $10^{-12}$. Such a quantum computer, with its lower error rates as compared to a “practical fault-tolerant quantum computer” (again, as defined in [80]), could break RSA-2048 encryption keys, could solve “complex chemical simulations” and could optimize very large industry-scale algorithms [80].

[25] Blue Jay is slated to house approximately 100,000 physical qubits and is planned for 2033 [65,81].

[26] As compared to the previously given present state-of-the-art equivalent inverse COP of 250 for 4.5 K helium cryogenic plants [52–57], the present state-of-the-art for 2 K helium cryogenic plants is 1,000 [57].

[27] Other solutions exist, reference [90,91] as examples.

dilution refrigerators will likely be adversely affected. This is not to say that dilution refrigerators cannot function at higher final stage precooling temperatures; in fact, “dry” dilution refrigerators have been demonstrated to function at final stage precooling temperatures above 6 K [19,20,92][28] and methods to reduce thermal loads on the dilution core have been proposed in [90,94,95]. Ultimately, replacing cryocoolers in modern dilution refrigerators with a 4.5 K liquid helium cryogenic plant-coupled final precooling stage does not require a novel solution, but does necessitate reevaluation of the dilution unit to match the performance of modern dry dilution refrigerators.

## 5. Capital Cost Estimates for Liquid Helium Cryogenic Plants

An estimate of liquid helium cryogenic plant capital costs[29] for future quantum computing applications, inclusive supplemental costs, such as those associated with inventory storage, instrument air systems, control systems, distribution systems, etc. are derived in Appendix 1 and summarized in Equation (2) (which is an update of Equation (8) from Appendix 1 with the coefficient increased by 66% to account for the aforementioned additional costs and is valid from $R[kW]$ from 0.01 to 29 kW).

$$C[USD] = 7,124,000 \times (R[kW])^{0.63} \tag{2}$$

In Equation (2), $C[USD]$ is the sum capital cost, in April 2026 US Dollars ($\text{USD}_{\text{April,2026}}$)[30], of a helium cryogenics plant and $R[kW]$ is the refrigeration power of such a plant normalized to a temperature of 4.5 K. Equation (2) does not include the cost of the helium inventory, as its contribution to the overall capital cost of the cryogenics plant is comparatively small, as discussed now.

Estimates for the quantity of helium required in large helium cryogenic systems are readily available, with selected values compiled in Table 3. Given the scale of some of the facilities in Table 3 (where, in some cases, cryogenic distribution system lengths can be on the order of tens of kilometers), the average of the lowest 25% of values in the “inventory divided by equivalent 4.5 K refrigeration power” column is taken as a proxy for helium inventory requirements in future quantum computing facilities. This yields a total helium inventory requirement of approximately 66 kg of helium per kW of equivalent 4.5 K cooling power or roughly 4,700 $\text{USD}_{\text{April,2026}}$[30] per kW of equivalent 4.5 K cooling power[31, 32, 33], which again is negligible compared to the cost of a helium cryogenics plant. Also, as opposed to $^3He$, which will be discussed later here, no imminent crisis in the global helium-4 supply is expected before 2060 [98], after which it is uncertain if helium supply chains will become strained. If this were to happen, having cryogenic systems with good leak tightness would have a positive impact, perhaps significantly so, on operational expenditures.

---

[28] Also note [93] as well for “wet” dilution refrigerators.

[29] See Appendix 1 for a list of excluded costs.

[30] Inflation adjustments throughout this work are performed using the Producer Price Index for the Industrial Machinery Manufacturing Industry as published by the U.S. Bureau of Labor Statistics [96].

[31] This assumes a 2025 base price of Grade-A (99.997% or greater) Helium of 12 $\text{USD}_{\text{April,2026}}$[30] per cubic meter, with density taken at 101.325 kPA absolute and 15 °C [97].

[32] Although helium cryogenic plants typically require helium of higher purity than Grade-A, even a threefold increase in helium cost relative to Grade-A helium would contribute negligibly to the total estimated cost of cryogenic plants with refrigeration capacities below 30 kW at 4.5 K.

[33] Additionally, if the required helium inventory for a quantum computing facility became larger, say the average of the middle 50% of values in the “inventory divided by equivalent 4.5 K refrigeration power” column of Table 3 (or approximately 258 kg of helium required per kW of equivalent 4.5 K cooling power, 3.9 times greater cost per kW of equivalent 4.5 K cooling power as compared to the previously-derived figure), these helium costs would still be insignificant relative to the cost of the cryogenic plant.

| Cryogenic system | Equivalent 4.5 K refrigeration power [kW] | Total Helium inventory [kg] | Inventory divided by equivalent 4.5 K refrigeration power [kg/kW] | Reference(s) |
| --- | --- | --- | --- | --- |
| SLHC | 39.0[35] | 1,000[34,35] | 26 | [99] |
| ERL @ Daresbury | 14.0[35] | 1,000[34,35] | 71 | [99] |
| ERL @ Cornell | 40[35] | 4,000[34,35] | 100 | [99] |
| LCLS-II at SLAC | 36.0 | 4,000[34] | 111 | [100] |
| SPL | 16.0[35] | 2,000[34,35] | 125 | [99] |
| KSTAR | 9.0 | 1,400[34] | 156 | [46,101,102] |
| MINERVA | 3.5 | 730 | 209 | [103] |
| FAIR | 48.0[35] | 11,000[34,35] | 258 | [99] |
| ITER | 65.0[35] | 20,000[34,35] | 308 | [99] |
| JT-60SA Tokamak | 9.0 | 3,600[34] | 400 | [105] |
| ILC mountain site | 19.0 | 8,200[34] | 432 | [106] |
| SST-1 | 1.3 | 600[34] | 462 | [46] |
| HERA | 32.0[35] | 15,000[35] | 469 | [104] |
| European XFEL | 12.0[35] | 8,000[34,35] | 667 | [99] |

Table 3: Estimates of equivalent 4.5 K refrigeration power and total helium inventory for various cryogenic facilities.

Another shortcoming of Equation (2) is that it does not reflect that helium cryogenic plants will need to be sized with additional cooling capacity to overcome the cryogenic distribution losses between the plant and any item(s) being cooled. This is in contrast to cryocoolers, which are often affixed directly to the item(s) requiring cooling, or connected via flexible thermal linkages, which introduce a thermal impedance, which can be on the order of 7.5% of the cryocooler’s cooling capacity near 4 K[36]. The additional cryogenic plant capacity required to offset cryogen distribution losses, on the other hand, is approximated in Appendix 2. To summarize, distribution losses for quantum computing facilities utilizing liquid helium cryogenic plants are estimated as 24.9% of the capacity of the cryogenic plant, and on a heat leak per meter of vacuum insulated transfer line basis, typically, a heat leak of 0.97 W/m can be achieved without active shield cooling and heat leaks as low as 0.04 W/m can be achieved with active shield cooling (around 24 times less, highlighting the importance of active shielding) [109].

To account for uncertainties when estimating heat loads, an “overcapacity factor” is commonly applied to provide additional design margin. Typically, this factor is applied after a more rigorous analysis involving preliminary process flow schematics, building layouts, etc. is performed; however, here such luxury does not exist. Nonetheless, such overcapacity factors tend to be near 1.5 [110–114], with sometimes an additional factor near 1.15 being considered for cryogenic plant performance degradation over time [115]. Applying the 1.5 overcapacity factor to the distribution losses of Appendix 2 yields Equation (3).

[34] It is assumed here that the unit of “tons” given in the associated reference meant metric ton.

[35] Estimated from figures in [99] and [104].

[36] An estimate of flexible thermal linkage impedance is gathered from [107], where thermal linkages were used between Cryomech PT415-RM cryocoolers and the respective flanges of a dilution refrigerator (a modified Leiden Cryogenics B.V. model DRS-CF3000 with 5 µW of cooling power at 12 mK or 3 mW of cooling power at 120 mK [108]). These thermal linkages had a thermal conductance of 7.5 W/K at 4 K and were designed to keep temperature gradients between the cryocooler stages and the respective dilution refrigerator flanges below 5%. Utilizing thermal straps with the equivalent thermal conductance on a Cryomech PT425-RM cryocooler [36] would yield an approximately 7.5% reduction in refrigeration capacity when operating at a fixed base temperature of 4.2 K relative to a direct-mount cryocooler configuration.

$$C[USD] = 8{,}700{,}000 \times (R[kW])^{0.63} \tag{3}$$

As before, $C[USD]$ is the capital cost, in $\text{USD}_{\text{April,2026}}$[30] and $R[kW]$ is the refrigeration power normalized to a temperature of 4.5 K.

It is important to note that the cost estimates developed herein utilize formulae originally derived from cryogenic systems with different overall intentions than those which can be expected in future quantum computing facilities. For example, as noted in [17], quantum computing facility cryogenic distribution systems may face challenges not universally encountered by other cryogenic distribution systems, including the need for stable, low-vibration cooling at multiple temperature levels while also accommodating long distances, variable loads, and frequent connection points. Additionally, cryogenic distribution systems for future quantum computing facilities may need to be segmented to accommodate partial operation, allowing individual or smaller groups of dilution refrigerators to be installed, isolated, removed, and serviced without disrupting the broader fleet. This could introduce complexity due to additional piping, valving, telemetry and relieving systems, each of which would increase the heat load associated with the distribution system. Although attempts were made to overcome some of these discrepancies, it is challenging to discern how close Equation (3) will be at predicting the costs of actual liquid helium cryogenic plants for quantum computing applications until such facilities are built (to the best of the authors’ knowledge, no such system has yet been constructed).

## 6. Capital Cost Estimates for Cryocoolers Suitable for Dilution Refrigerator Integration

Cost estimates for commercially available packaged cryocoolers with cooling capacities ranging from 0.1 to 10 W at 4.2 K are available in literature and are summarized by Equation (4)[37], where $C[USD]$ is the cryocooler capital cost in $\text{USD}_{\text{April,2026}}$[30] and $r[W]$ is the refrigeration power normalized to a temperature of 4.5 K [37]. Information pertaining to the derivation of Equation (4) is found in Appendix 3.

$$C[USD] = 69{,}500 \times (r[W])^{0.38} \tag{4}$$

Because cryocoolers have generally lower efficiencies than liquid helium cryogenic plants, Equation (4) needs to be further modified to account for the additional capital costs associated with ambient-temperature heat removal systems, which are assumed here as being chilled water systems. Such chilled water systems are further assumed as being standard offerings with dual electric centrifugal compressors whose capital costs are 112.34 $\text{USD}_{\text{April,2026}}$[30] per kW of water cooling [116][30]. Given that chilled water system capital costs are proportional to the amount of heat being rejected into the chilled water system, an estimate can be made of the cost savings of precooling dilution refrigerators when switching from a network of distributed Cryomech PT425-RM cryocoolers to a modern helium cryogenic plant[38].  This is assessed in Equation (5)[39], where, as before, $R[kW]$ is the dilution refrigerator precooler cooling power normalized to a temperature of 4.5 K.

[37] It is important to note that cryocooler capital costs predicted by Equation (4) will not necessarily reflect commercial pricing (e.g. order configuration, service package, volume discounts, etc.).

$$\Delta C_{H2O}[USD] = 151,000 \times R[kW] \tag{5}$$

It is important to acknowledge that future fault-tolerant quantum computer implementations and their associated infrastructure could consume water on the same order of magnitude as today’s hyperscale conventional data centers if evaporative cooling towers are used extensively [80].

An additional consideration for the capital cost differences between a fleet of distributed cryocoolers and a single liquid helium cryogenic plant of equivalent capacity is the space utilization of the infrastructure.  Calculations are provided in Appendix 4, however, it appears that no appreciable building cost difference exists between a network of distributed cryocoolers versus a single liquid helium cryogenic plant with matching 4.5 K cooling capacity when the cooling capacities are between 500 to 10,000 equivalent W at 4.5 K.

## 7. Operating Cost Estimates

By applying an average of the previously-derived 28.9 mW per physical qubit present-technology cooling estimate at 4.5 K, an assessment of operating costs can be made for small fully fault-tolerant quantum computers[24], such as IBM’s Blue Jay.  Assuming electrical costs of 13.51 cents per kilowatt-hour (the April 2026 industrial end-use sector average price of electricity to ultimate customers in Illinois, USA [117]), it would cost approximately 6,539,000 $USD_{April,2026}$ per year to continuously run the 425 Cryomech PT425-RM cryocoolers (representing 5.5 MW of input power) required to meet the hypothetical 4.5 K cooling demands of the IBM Blue Jay.  In addition, assuming an ambient-temperature chilled water heat removal system with a COP of 7.0 (consistent with [118,119,116]), an additional 790 kW of input power would be required, which would cost approximately 934,000 $USD_{April,2026}$ per year to run continuously.  In total, such costs would be 7,473,000 $USD_{April,2026}$ per year to run a small fully fault-tolerant computer utilizing distributed cryocoolers.

These cryocooler operating costs are in stark contrast to those estimated for liquid helium cryogenic plants.  Accounting for the previously given distribution losses and the overcapacity factor on those distribution losses, a liquid helium cryogenic plant of roughly 4.0 kW equivalent capacity at 4.5 K would need to be procured for IBM’s Blue Jay.  Using the liquid helium cryogenic plant efficiency correlation of [51] (as seen in Figure 1), such a cryogenic plant would require approximately 1.2 MW of input power[9], which would cost approximately 1,406,000 $USD_{April,2026}$[30] per year to continuously operate.  Further, the ambient-temperature chilled water heat removal system operating costs would be approximately 201,000 per year (using the previous COP assumption), which in total is 1,607,000 $USD_{April,2026}$ per year, or approximately 4.7 times less on a yearly basis as compared to the aforementioned distributed Cryomech PT425-RM cryocoolers.  Given that utility-scale fault-tolerant quantum computers are expected to require more than one million physical qubits [120], the associated cost savings become so substantial that the use of distributed cryocoolers is economically untenable relative to centralized cryogenic plants, as discussed in Section 10. Figure 2 highlights these operating cost savings, noting that it was developed assuming liquid helium cryogenic plants have inverse COP’s equivalent to those approximated in [51][40], that the efficiency of cryocoolers suitable for use in dilution refrigerators is equivalent to that of the Cryomech PT425-RM calculated previously [36,37] and that the COP of any ambient-temperature chilled water heat removal systems is equal to that given in the preceding paragraph.

---

[38] Note that the derivation of this equation assumed the previously calculated inverse COP for the Cryomech PT425-RM cryocooler and an assumed inverse COP of 300 (20% higher inverse COP than present state-of-the-art [52]) for a liquid helium cryogenic plant.  This liquid helium cryogenic plant inverse COP was scaled by the previously given distribution losses and the overcapacity factor to yield an inverse COP of 562.

[39] In addition, chilled water distribution systems for cryocoolers will very likely be more complicated due to needing to feed a plethora of cryocooler compressors, as opposed to the smaller number of components requiring water cooling in liquid helium cryogenic plant-cooled implementations.

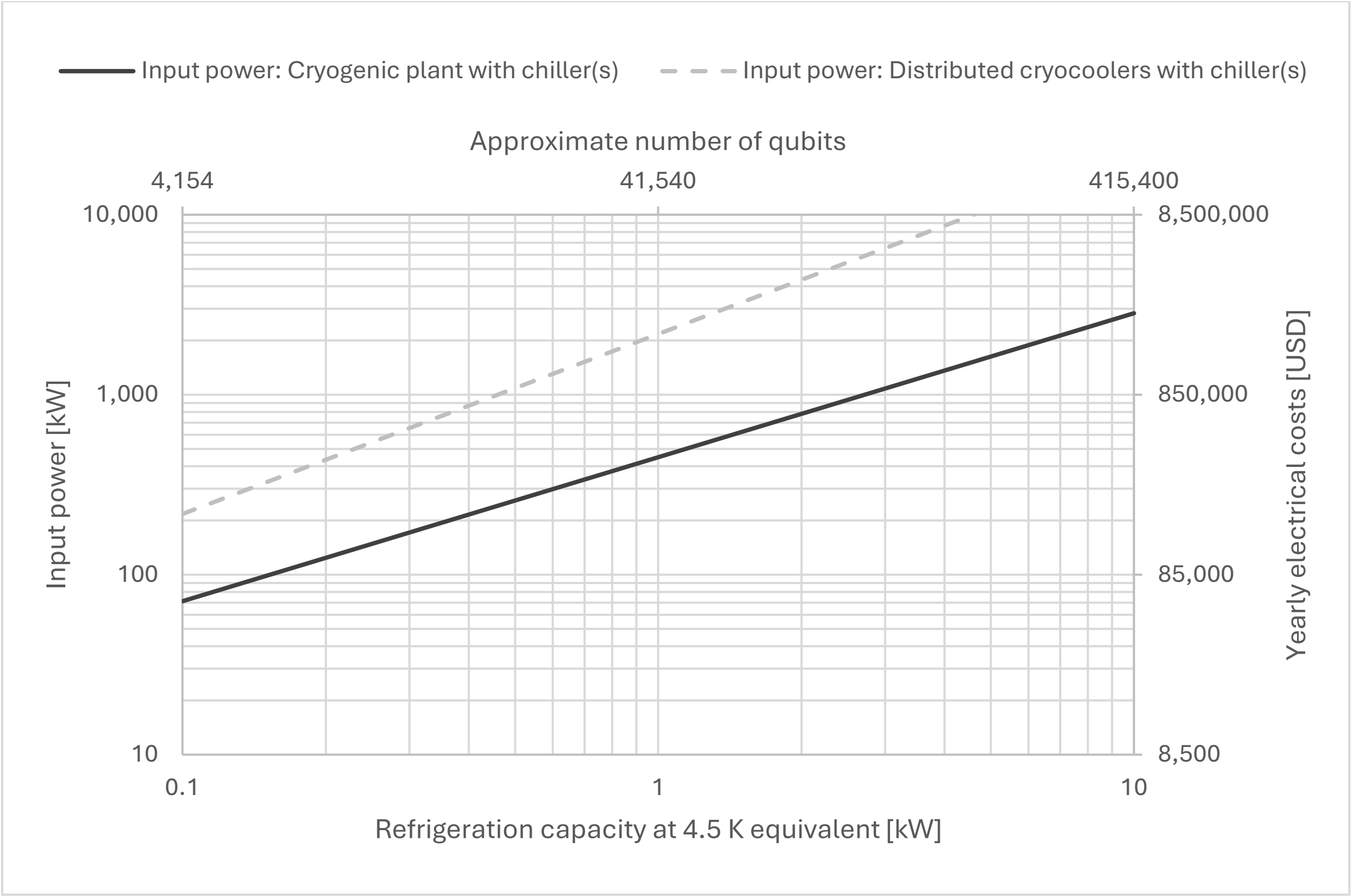

Figure 2: Input power consumption versus 4.5 K refrigeration capacity comparison between cryogenic plants and pulse tube cryocoolers[9].

Compared to conventional enterprise data centers, which commonly consume from 1 to 5 MW of power, and hyperscale data centers, which routinely consume in excess of 50 MW of power per facility [121], the cryogenic cooling infrastructure for both liquid helium cryogenic plant and distributed cryocooler-cooled small fully fault-tolerant quantum computers[24] are expected to consume input power on the same order of magnitude as conventional enterprise data centers (again, the liquid helium cryogenic plant is expected to consume 4.7 times less energy than the equivalent distributed Cryomech PT425-RM cryocoolers). For reference, 1 MW of power is approximately equal to the average residential energy consumption in the United States for 2,000 people [117,122].

When operating liquid helium cryogenic plants, it is important to ensure that all interconnected systems are as leak tight as can be reasonably achieved, given that a total helium loss rate of 10% per year represents a challenging [123] yet attainable target[41]. Additionally, it is important to emphasize that helium losses during power outages [126,127], purging and commissioning activities [124,128] should be specifically considered in the design stage of the cryogenic system, as those can be substantial. Example helium losses at facilities utilizing helium cryogenic plants are given in Table 4. If such losses are not controlled, the operating expenses associated with the liquid helium cryogenic plant(s) may become substantial.

[40] The regression of [51] gives a more conservative value for 1/COP above 1 kW as opposed to the regression developed for reference [47–50] “standard” helium cryogenic plants. Additionally, see footnote 13.

| Cryogenic system | Total inventory [kg] | Total inventory loss rate per year | Reference(s) | Publication year |
| --- | --- | --- | --- | --- |
| Tevatron at Fermilab | 15,000 | 225% | [129] | 2006 |
| LEP2 at CERN | 12,000 | 166% | [129] | 2006 |
| CEBAF and FEL at Jefferson Lab | 11,500 | 130% | [129] | 2006 |
| HERA | 15,000 | 30 to 120% | [129] | 2006 |
| Jefferson Lab, all systems combined[42] | 15,000 | 90% | [130] | 2017 |
| PTF at GSI | Unknown | 40 to 80% | [131] | 2014 |
| LCLS-II at SLAC | 4,000[34] | 63%[43] | [100,132] | 2025 |
| RHIC | 43,000 | 60% | [129] | 2006 |
| ESS (commissioning) | 3,000[44] | 50% | [133,134] | 2015-2020 |
| LHC at CERN, Run 1 (2009 to 2013) | 130,000 | 17 to 31%[45] | [124] | 2015 |
| ESS (operations) | 3,000[44] | 25% | [133,134] | 2015-2020 |
| LEP2 at CERN | 14,700 | 23% | [55] | 1999 |
| LHC at CERN, Run 3 (2022 to 2026) | 136,000 | 10%[46] | [124,125] | 2025 |

Table 4: Estimates of equivalent 4.5 K refrigeration power and total helium inventory for various cryogenic facilities.

Another consideration for liquid helium cryogenic plant operations is their required staffing during routine operations[47], which ultimately represents an operational expenditure, the magnitude of which depends on several factors including local market conditions. As a first example, twelve, presumed here to be Full-Time Equivalent (FTE) technicians [100], are required for 24/7 operations of the two liquid helium cryogenic plants at SLAC’s LCLS-II, each with an equivalent cooling capacity of 18 kW at 4.5 K [126]. In addition to this twelve-person technician group, a twelve-person engineering group is also partially utilized to support the operations of the two LCLS-II liquid helium cryogenic plants. In total, it will be assumed here that sixteen FTEs support the two cryogenic plants, which represents a ratio of 0.44 FTEs required per equivalent kW of cooling power at 4.5 K (with 24/7 coverage). A second example comes from CERN’s LEP2, where for operations and maintenance, a team of sixteen to seventeen (again, presumed here to be FTEs) were needed for the combined 72 kW equivalent cooling power at 4.5 K system[48,49] [135,136]. This represents a slightly lower ratio of 0.23 FTEs required per equivalent kW of cooling power at 4.5 K[49]. The final example comes from CERN’s LHC where an operations team of 20 FTEs[50] was required for 24/7 coverage for 144 kW of equivalent cooling power at 4.5 K [138,139]. This represents a slightly lower ratio of approximately 0.14 FTEs required per equivalent kW of cooling power at 4.5 K[50]. However, per [37,125,140,141], this ratio increased after a regrouping which added support for four additional refrigerators [140], resulting in a staffing level in 2024 of approximately 0.2 FTEs required per equivalent kW of cooling power at 4.5 K. On average, it appears that roughly 0.25 FTEs are required per kW of equivalent cooling power at 4.5 K for a liquid helium cryogenic plant cooled system with cooling powers exceeding 10 kW per plant[51].

---

[41] This is consistent with values identified at CERN’s LHC, where a “symbolic” 10% loss rate was set [124] and achieved in the LHC’s third run from 2022 to 2026 [125].

[42] Note that [130] states that newer systems, such as the Hall D Refrigerator (HDR) have much lower loss rates than other systems at Jefferson Lab.

[43] Reference [132] cites approximately 5 tons of helium being vented at SLAC in two years due to power outages – this loss rate was averaged to a yearly basis here. Additionally, mitigation efforts are underway at SLAC to reduce these loss rates. Reference [100] states that such helium losses account for 7% of their 15 million dollar annual cost for operating a single LCLS-II cryoplant, or approximately one million dollars per year.

[44] This number does not account for the helium in the second fill liquid helium storage tank attached to the accelerator cryoplant [133].

[45] A major source of losses was attributed to leak testing, purging and commissioning [124].

[46] This meets or exceeds the “symbolic threshold” established during CERN’s first run [124].

[47] Staffing levels vary throughout the lifetime of a project, and oftentimes staffing levels vary between commissioning and routine operations stages as well. As an example, consider [126], which provides details regarding staffing required from the start of the design process through the installation and commissioning stages.

This contrasts with cryocoolers, specifically those made by Cryomech, which have Mean Time Between Maintenance (MTBM) periods ranging from 20,000 to 85,000 hours [12,142]. Assuming that sixteen hours of labor are needed at the end of each MTBM cycle[52] and that the servicing of individual cryocoolers can be staggered, a single FTE is needed to perform cryocooler maintenance below roughly 880 cryocoolers within a single facility (or approximately 6 kW of equivalent cooling power at 4.5 K [36,37])[53]. Given that a single cryocooler failure within the distributed network of cryocoolers would likely not impact quantum computing facility performance in an appreciable manner[54] (unlike a liquid helium cryogenic plant, which may have single-point failure modes if not explicitly identified and mitigated), it will be assumed here that for cryocoolers, 0.17 FTEs are required per equivalent kW of cooling power at 4.5 K for operations, which is slightly less than for the liquid helium cryogenic plant.

---

[48] As noted in [135,136], the total equivalent cooling power at 4.5 K for LEP2 changed during the winter shutdown of 1998/1999 from 48 kW to 72 kW as individual refrigerators were upgraded.

[49] It is not clear if the operator coverage was 24/7 based on [135,136].

[50] Note that [137] specifies that this 20 FTE group is assisted by four further support teams with specialties ranging from mechanics to process controls and metrology.

[51] The complexity of liquid helium cryogenic plants, their connected distribution systems and the item(s) being cooled vary widely between implementations. For these reasons, and others, the staffing requirement calculated here should be taken as a loose approximation and not as a definitive measure of staffing required for liquid helium cryogenic plant-cooled systems.

[52] This attempts to account for the procurement and installation of new adsorbers or, if needed, the shipment of the entire cryocooler assembly to an off-site dedicated maintenance facility and the subsequent reinstallation of the cryocooler at the quantum computing facility. Numbers are based off of Fermilab experience.

[53] Again, this estimate assumes that routine cryocooler maintenance can be staggered. Because of this, unplanned (and potentially simultaneous) cryocooler failures and the additional resources needed to handle them are not accounted for.

[54] The impact of a single cryocooler failure can vary depending on the architecture of the quantum computer. It is assumed here that a single cryostat (assumed to contain one to four cryocoolers) experiencing failure can be removed from service without significantly disrupting operation of the overall quantum computer.

## 8. Example CAPEX and OPEX for Fully Fault-Tolerant Quantum Computers

Two example systems will be examined here, with definitions consistent with the aforementioned practical fault-tolerant and the small fully fault-tolerant quantum computers of [80][24]. The practical fault-tolerant system will be assumed as being ten[55] IBM System Two implementations within a single facility, consistent in order of magnitude what is shown for IBM’s Poughkeepsie quantum computing facility from 2025 [143]. These System Two implementations will again assume three IBM Heron r1 within a single cryostat, for a total of 399 physical qubits per System Two. The small fully fault-tolerant system will be assumed as requiring the 2,900 W of equivalent 4.5 K cooling power previously approximated for IBM’s Blue Jay.

The capital expenditures (CAPEX) for a liquid helium cryogenic plant are calculated by Equation (3). Cryocooler CAPEX is calculated by Equation (4)[56] plus the additional chilled water capital costs, Equation (5). For the liquid helium cryogenic plant, operational expenditures (OPEX) are calculated assuming liquid helium cryogenic plants have inverse COP’s equivalent to those approximated in [51][40] (see Figure 1) and the operating costs of the associated ambient-temperature chilled water heat removal systems are consistent with systems having COP’s equal to those given in Section 7. For cryocoolers, the OPEX were equivalent to that of the Cryomech PT425-RM calculated previously (again, as was done for Figure 2) [36,37] plus the ambient-temperature chilled water heat removal system costs, using the same assumptions as were made here for the liquid helium cryogenic plant. The results of this comparison are given in Table 5.

| Cost item | Practical fault-tolerant quantum computer[24] [$USD_{April,2026}$[30]] | Small, fully fault-tolerant quantum computer[24] [$USD_{April,2026}$[30]] |
| --- | --- | --- |
| Expected equivalent 4.5 K cooling power [W] | 115 | 2,900 |
| Cryoplant CAPEX[57] | 2,231,000 | 17,015,000 |
| Cryoplant yearly OPEX | 94,000 | 1,247,000 |
| Cryocooler CAPEX | 2,452,000 | 61,650,000 |
| Cryocooler yearly OPEX | 297,000 | 7,460,000 |

Table 5: Cost comparison between assumed small and large fully fault-tolerant quantum computers.

Interestingly, the yearly OPEX associated with liquid helium cryogenic plant operations are near the 3% of CAPEX reported for CERN’s LHC [144]. A further analysis of CAPEX and OPEX for liquid helium cryogenic plant-based systems and distributed cryocooler-based systems is done in Section 11.

## 9. Discussion on Availability

A common reference used for classifying conventional data center redundancy is the Uptime Institute’s Tier Classification System, which utilizes four tiers. Globally, the most common tier classification is Tier III [145–147], which requires redundancy of all capacity components and the ability for infrastructure to be concurrently maintainable with only one independent distribution path serving computer equipment at any given time [148]. Further, achieving this Tier requires that each and every capacity component and element in the distribution path has the ability of being removed from service on a planned basis without impacting any of the computer equipment [148]. For a liquid helium cryogenic plant specifically, this would require having at least one spare warm compressor installed and similar measures taken for other components including turbines, adsorbers, purifiers, control systems, etc. Additionally, to ensure that the liquid helium cryogenic plant can still operate while a subcomponent is undergoing maintenance, provisions must be made for adequate bypass paths around each redundant component.

---

[55] Generally, liquid helium cryogenic plants are not used below 100 W of cooling capacity at 4.5 K.

[56] The sum of scaled cooling powers at 4.5 K of a single Cryomech PT425-RM was used for variable $R[W]$ in Equation (4) and then, the resulting cost of a single cryocooler was multiplied by the number of cryocoolers required to reach the desired cooling power [36,37].

[57] As discussed in Section 5, these numbers exclude the so-called “overcapacity factors.”

To determine the approximate availability required for a liquid helium cryogenic plant to potentially meet the Uptime Institute’s Tier III standard, reported availability of actual data centers from the Uptime Institute will be used. However, the Uptime Institute is clear – an analysis considering all subcomponent Mean Time Between Failures (MTBFs) at a given site which then outputs the overall predicted availability of such site cannot be used to “match” a “Tier” rating corresponding to actual measured site availabilities [148]. Nonetheless, the Uptime Institute has collected a representative set of availability data from operational data centers across its four tiers. There, the reported availability values are 99.67% for Tier I data centers, 99.75% for Tier II data centers, 99.98% for Tier III data centers, and finally, 99.99% for Tier IV data centers [148]. Given that the present discussion concerns future quantum computing facilities in general, and not a specific site installation, only an estimate of required cryogenic plant availability can be made which then “matches” actual measured site availabilities from the Uptime Institute for each tier. Availability data for helium cryogenic plants is widely reported in literature. Table 6 provides an overview of selected helium cryogenic plant availabilities for past, present and future helium cryogenic plant systems.

| Cryogenic system | Reference(s) | Type | Availability |
| --- | --- | --- | --- |
| CRAFT | [149] | Target | 82.0 to 98.1%[58] |
| LHC at CERN, Run 1 (2009 to 2013) - overall[59,60] | [125] | Actual | 95.7% |
| International Fusion Material Irradiation Facility (IFMIF) accelerator facility | [150] [61] | Target | 96.3% |
| Central Helium Liquefier for Fermilab’s Tevatron | [150,151][61] | Actual | 97.0 to 99.5%[62] |
| LCLS-II at SLAC | [127] | Actual | 97.0%[63] |
| LHC at CERN, Run 2 (2015 to 2018) | [125] | Actual | 97.2% |
| TTF at DESY | [150][61] | Actual | 97.5% |
| LEP at CERN | [150,151][61] | Actual | 97.8 to 99.3% |

[58] 82.0% is the initial inherent availability of the CRAFT 200 W at 4.5 K refrigerator. This rather low availability is attributed to, amongst other things the availability of spare parts, the use of components lacking standardization and maintenance measures not being optimized – however, this figure is expected to rise to 98.1% once “the optimization of spare parts preparation” is completed [149].

[59] Note that a global cryogenics availability of 90% was observed during the first LHC beams, after which “mitigation programs were put in place” [137].

[60] Highest margin and redundancy for all three recent runs [125].

[61] Availabilities reported in [150] correspond to “hardware availability” as defined in [150].

[62] Availability appears to improve after an estimated 5,000 hour “observation period,” where problems related to the fabrication and installation are fixed and operators are trained [151].

[63] This figure corresponds to the intrinsic availability of the cryoplant; note that the operational availability of the cryoplant per [127] is 92%. Additionally, both intrinsic and operational availabilities were computed using data collected from three years of operations of cryoplant 1 at SLAC’s LCLS-II.

| | | | |
|---|---|---|---|
| ITER combined cryoplant | [152] | Target | 97.9%[64] |
| PIP-II Superfluid Helium Cryogenic Plant at Fermilab | [153] | Target | 98.0% |
| LHC at CERN, Run 3 (2022 to 2026)[65] | [125] | Actual | 98.5% |
| LCLS-II at SLAC | [100] | Target | 98.6% |
| HERA at DESY | [150][61] | Actual | 98.6% |
| RAON cryogenic system | [154] | Target | 99.0%[66] |
| Jefferson Lab, CHL-1 | [155,156] | Actual | 99.0% |
| TRISTAN electron-positron collider at KEK | [151] | Actual | 99.2% |
| LHC at CERN, Run 1 – per sector[60, 67] | [137] | Actual | 99.3% |
| Synchrotron SOLEIL | [157] | Actual | 99.7% |

Table 6: Cryogenic systems and their targeted or actual measured availability.

Availability of cryogenic facilities is influenced by a multitude of factors beyond the reliability of individual components. Mechanical equipment often requires overhaul and preventive maintenance after approximately 15,000 to 40,000 operating hours [158,159], making system redundancy essential in avoiding downtime during maintenance. Further, selection of mechanical equipment also impacts required maintenance schedules and downtime. For example, modern liquid helium cryogenic plants have largely replaced the lower reliability and higher maintenance[68] reciprocating expansion engines with turboexpanders which tend to show strong reliability [163].

Beyond equipment maintenance, the ability to respond quickly and effectively to transient events also plays an important role in maintaining system availability. Automated response systems, operator training and 24-hour operator coverage can help mitigate such events and prevent failures which might otherwise require a full system warmup [100]. Availability can also be limited by factors external to the cryogenic equipment itself. For example, [164] reports that at CERN, “usually more than two thirds of stops are due to utilities (electricity, control system, water, etc.).” Of course, such stops can be reduced by adhering to the requirements of any of the Uptime Institute’s Tier standards. Overall, cryogenic plants with “availability above 99 % can be obtained with preliminary criticality analysis, built-in redundancy and overcapacity and preventive maintenance” [164].

When evaluating the requirements of liquid helium cryogenic plants for future quantum computing applications, it will be assumed that the plants will need to meet both the N+1 redundancy requirement for a Tier III site[69] and have a net availability equaling to or exceeding 99.98%, matching the representative net availability of Tier III sites given by [148]. Additionally, the total availability of a redundant system will be calculated by[70]:

$$A_{total} = 1 - \left(1 - A_{single\ system}\right)^n \tag{6}$$

where $A_{total}$ is the availability of a combined parallel system comprising of $n$ subsystems each with $A_{single\ system}$ availability. Some representative results of applying Equation (6) with given single system availabilities are presented in Table 7, which is shown for reference only (stated again, the Uptime Institute is clear that “availability does not determine the Tier classification” [148]). As seen in Table 7, the representative site availability of a Tier III conventional data center can be achieved by employing two identical parallel cryogenic systems with single system availabilities of 99.0%. Therefore, the authors of this paper suggest that future quantum computing facilities utilizing liquid helium cryogenic plants specify and procure such systems with 99.0% availability or greater, notwithstanding utility failures outside of the scope of the helium cryogenic plant vendor design. Additionally, the authors of this paper urge future liquid helium cryogenic plant buyers for quantum computing facilities to acquaint themselves with recent survey data from the Uptime Institute [165] for conventional data centers. In those findings, 50% of the 754 surveyed respondents reported having an “impactful outage” in the past three years within their organization; further, 10% of those outages were reported as being serious or severe and an additional 18% of those outages were reported as being significant. These outages were caused overwhelmingly by power issues, with 45% of respondents surveyed reporting that power issues were the primary cause of their data center’s most recent impactful incident or outage. The second most common cause of impactful outages was related to cooling systems. For outages reported as being significant, severe or serious, human error was reported as being a major contributor in 31% of the cases and a moderate contributor a further 31% of the time (with 220 surveyed respondents). The most common cause of human error-related outages was reported (with 199 surveyed respondents) as staff failing to follow procedures (59%), followed by incorrect staff processes and procedures (36%) and installation issues and insufficient staff tied for third place (25% each)[71].

---

[64] This is the expected inherent availability of the cryoplant, which consists of three 4.5 K liquid helium plants, two 80 K helium loops and two LN2 liquefiers [152]

[65] Least margin and redundancy for all three recent runs, but greatest training and enhanced operational and maintenance procedures [125].

[66] Both of the two cryogenic plants in the RAON accelerator are being designed to accommodate this figure – each plant is expected to operate continuously for three years.

[67] There are “eight cryogenically independent sectors” [137].

[68] Reciprocating expanders previously in service at Fermilab have been reported to require maintenance approximately every 7,000 hours, which itself was an improvement from 3,000 hours [160]. Per [161], reciprocating expander maintenance was the third most severe driver in downtime for the Helium cryogenic facility serving the Tevatron behind only contamination within the Central Helium Liquefier. This contrasts to expansion turbines used for liquid helium cryogenic plants, which can have MTBFs around 250,000 hours [162].

| $A_{single\ system}$ | n = 1 | n = 2 | n = 3 | n = 4 |
| --- | --- | --- | --- | --- |
| 0.950 | 95.000% | 99.750% | 99.988% | 99.999% |
| 0.955 | 95.500% | 99.798% | 99.991% | 100.000% |
| 0.960 | 96.000% | 99.840% | 99.994% | 100.000% |
| 0.965 | 96.500% | 99.878% | 99.996% | 100.000% |
| 0.970 | 97.000% | 99.910% | 99.997% | 100.000% |
| 0.975 | 97.500% | 99.938% | 99.998% | 100.000% |

***Legend:***

| Tier | Representative site availability |
| --- | --- |
| I | 99.67% |
| II | 99.75% |

---

[69] It is the opinion of the authors of this paper that achieving a Tier IV rating is impractical for liquid helium cryogenic plant deployments because a Tier IV rating requires fully redundant and simultaneously operating mechanical systems as well as distribution paths [148]. This would imply that, in addition to having a fully redundant cryogenic plant, both plants would need to stay in constant operation, and would each require their own set of cryogenic transfer lines.

[70] Note that the derivation of Equation (6) follows directly from the standard probability of independent events, with event probability given by the unavailability $Q = 1 - A$, and the failure of the combined parallel system only occurring when each of the $n$ subsystems fails. For this to be true in practice, all $n$ subsystems would need to be fully independent from one another (per the Uptime Institute’s Tier III rating) which would negate any common-cause and shared-mode failures.

[71] Note that respondents could choose no more than three options in this poll.

| | | | | |
|---|---|---|---|---|
| 0.980 | 98.000% | 99.960% | 99.999% | 100.000% |
| 0.985 | 98.500% | 99.978% | 100.000% | 100.000% |
| 0.990 | 99.000% | 99.990% | 100.000% | 100.000% |
| 0.995 | 99.500% | 99.998% | 100.000% | 100.000% |
| 1.000 | 100.000% | 100.000% | 100.000% | 100.000% |

| | |
|---|---|
| III | 99.98% |
| IV | 99.99% |

Table 7: Comparison between single system availability and total combined parallel system availability.

## 10. Additional considerations

Another element of dilution refrigeration requiring attention before widespread deployment in future quantum computing facilities, and regardless of choice of precooling method, is the charge of $^3He$ required for present third-generation[3] [12] dilution refrigerator functioning. To highlight the issue, the IBM Heron r1 processor housed within a Bluefors Oy KIDE dilution refrigerator will be used once again as a baseline for estimation[72]. Additionally, the same assumption used previously, that a Bluefors KIDE dilution refrigerator is three Bluefors XLD1000 dilution refrigerators combined within a single cryostat, is employed here.

With these assumptions, and noting that a single Bluefors XLD1000 dilution refrigerator requires 40 STP Liters of $^3He$ for operations [166], a quantity of roughly 0.3 STP Liters of $^3He$ per physical qubit is computed. Given that $^3He$ prices are near 2,500 $USD_{April,2026}$[30] per STP Liter [98,167], it is evident that the cost of $^3He$ will be in the high tens of millions of $USD_{April,2026}$[30] for near-future quantum computing implementations such as IBM’s Blue Jay and even higher for utility-scale fault-tolerant quantum computers [91] unless the required quantity of $^3He$ per physical qubit is minimized. Further, in regards to $^3He$, [80] states that the current global supply of $^3He$ is tight and not anticipated to grow significantly as earthly deposits are extremely limited. As a result, the available supply of $^3He$ may be as much as one to three orders of magnitude below its future demand. While the usage of $^3He$ is separate from the discussion on choice of dilution refrigerator precooling method, it is worthwhile to note due to its potentially large financial burden and availability limitations.

Finally, although not considered elsewhere herein, the additional capital costs associated with the electrical infrastructure supplying power to the less efficient cryocoolers should be considered in greater detail. As a starting point, an example electrical distribution system was created for a bank of 44 cryocoolers in Appendix 5. There, the costs of electrical infrastructure is on the order of 18,000 $USD_{April,2026}$ per cryocooler. If applied to Table 5, these costs would range from 7 to 12% of the cryocoolers’ CAPEX for both example quantum computers.

## 11. Framework and Decision Guidance

The preceding capital and operational cost estimates are now conglomerated, in an effort to establish the economic viability of liquid helium cryogenic precooling for fourth generation dilution refrigerators. Using Equation (7) [168], the present-value life-cycle cost, $PVLCC$, can be established for a given lifetime, $X$ (in years).

$$PVLCC = CAPEX + \sum_{t=1}^{X} \frac{OPEX_t}{(1+r)^t} \tag{7}$$

[72] As given previously here, three Heron r1 processors are assumed to be housed within IBM’s System Two [65], which utilizes a Bluefors Oy KIDE dilution refrigerator [24].

Elsewhere in Equation (7), $CAPEX$ is the initial capital expenditure, $OPEX$ is the sum of all operating expenses per year and $r$ is the annual discount rate. Assuming an annual discount rate of 3% and a 10% CAPEX discount for the second liquid helium cryogenic plant, Figure 3 is obtained. In Figure 3, the corresponding change in color in each vertical bar represents the equivalent cooling power at 4.5 K at which changing from a network of distributed cryocoolers to a liquid helium cryogenic plant or N+1 liquid helium cryogenic plants begins to make economic sense for a given project lifespan. The estimated number of physical qubits corresponding to such an equivalent cooling power is presented on the secondary vertical axis, using the previously deduced conversion of 28.9 mW per physical qubit at 4.5 K.

a.

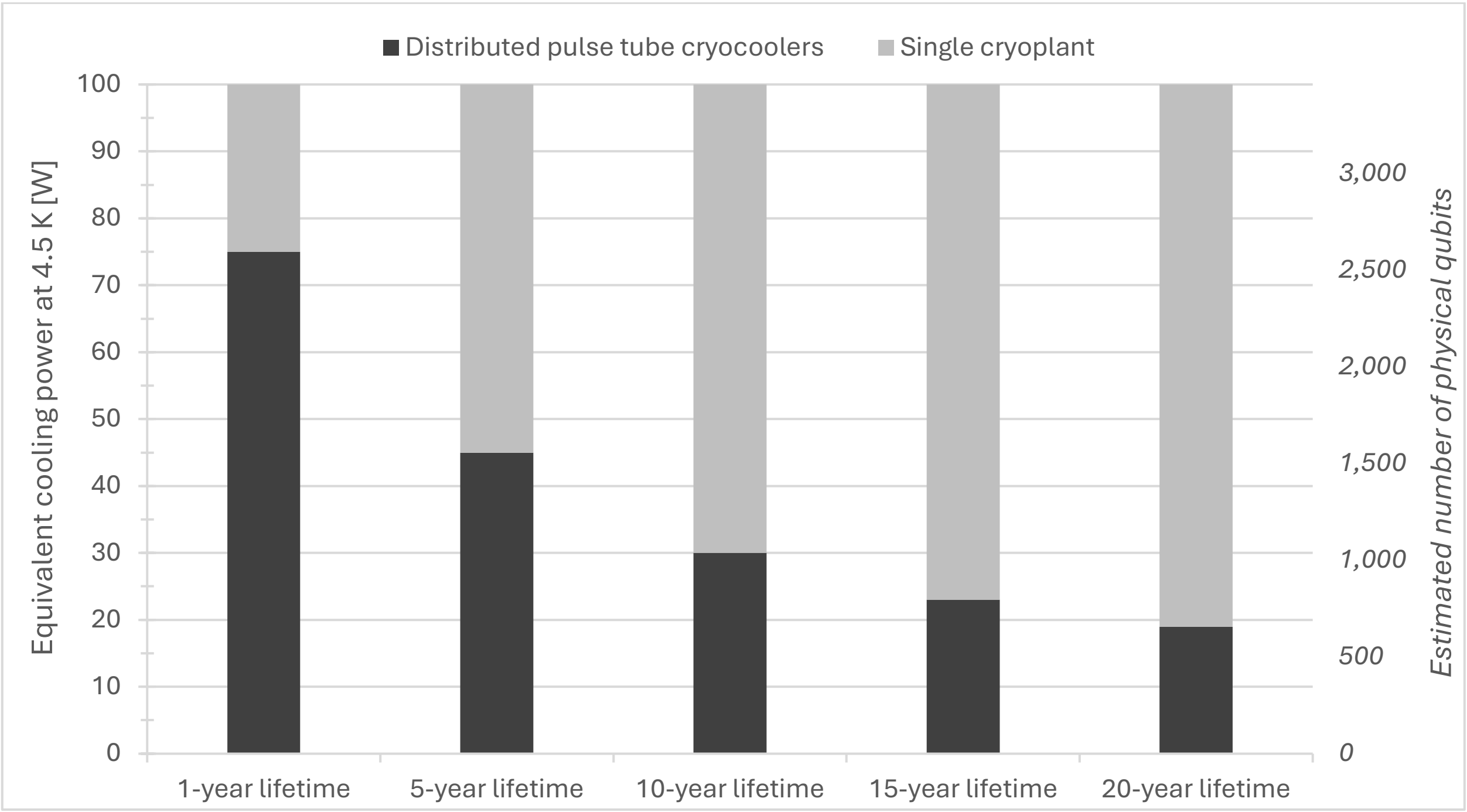

b.

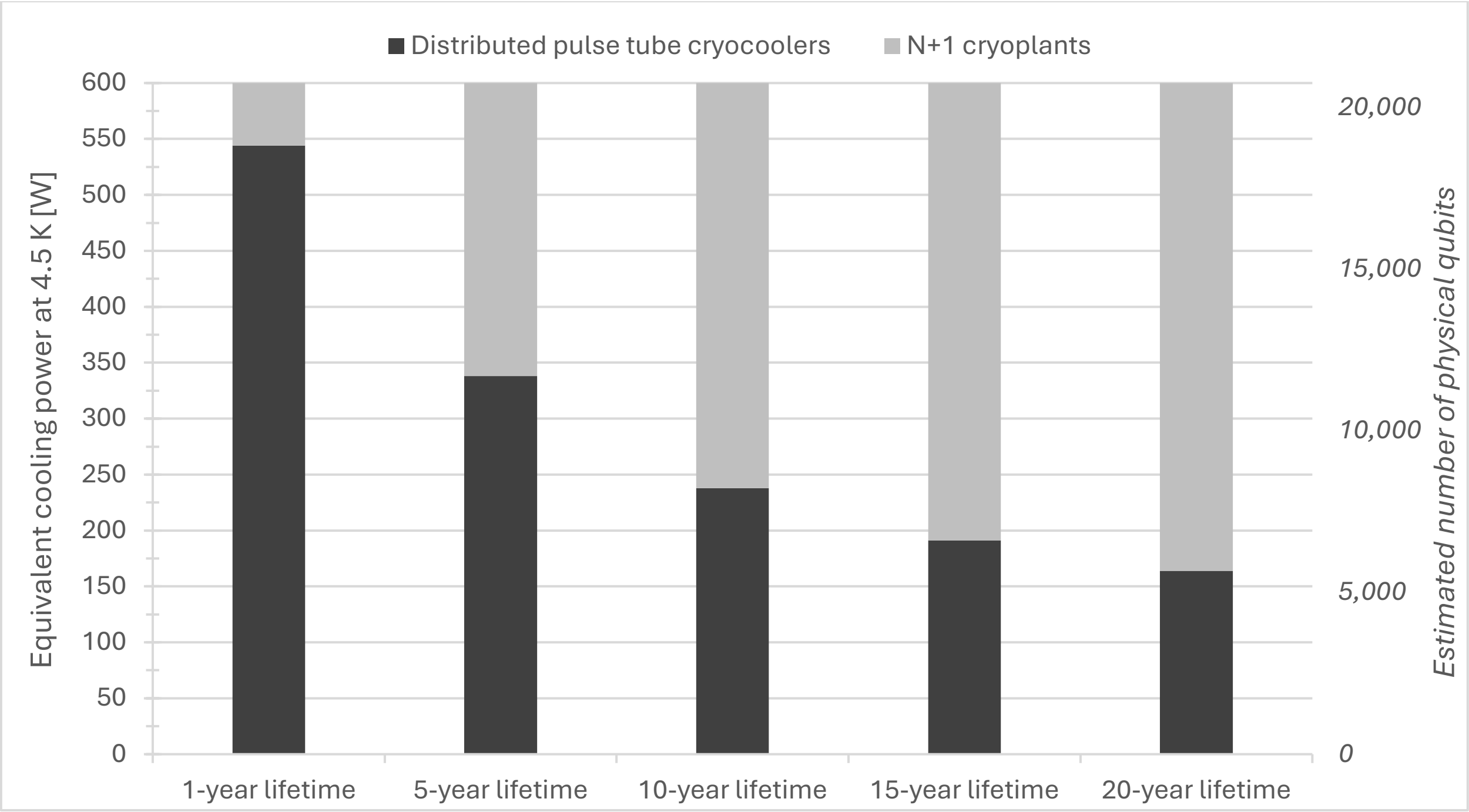

Figure 3: Breakeven points for differing 4.5 K cooling technologies depending on overall lifetime.

As is evident from Figure 3, a liquid helium cryogenic plant starts being economically viable near 30 W of equivalent cooling power at 4.5 K (assuming a 10-year lifetime) whereas an N+1 liquid helium cryogenic plant system begins to be economically viable near 238 W of equivalent cooling power at 4.5 K (with the same lifetime assumption). Although presently, liquid helium cryogenic plants are not commercially available at cooling powers below 100 W at 4.5 K equivalent [47,48,38], there are current developments targeting the gap of cooling powers between distributed cryocoolers and liquid helium cryogenic plants, such as Maybell Quantum Industries ColdCloud [31], whose lowest power configuration can provide between 60 to 100 W of equivalent cooling power at 4.5 K, with first commercial deployment planned for 2027. A more involved analysis utilizing a sensitivity analysis is performed in Appendix 6.

## 12. Conclusions

As demonstrated here, the principal advantage of utilizing liquid helium cryogenic plants for future fault-tolerant quantum computing implementations with superconducting qubits is the improved efficiency of such plants compared to present-day cryocoolers found in third generation[3] dilution refrigerator deployments. Nevertheless, the high capital cost, infrastructure requirements, and increased operational complexity associated with helium cryogenic plants may limit their practicality for smaller scale deployments of dilution refrigerators, where conventional cryocoolers found on third generation dilution refrigerators are likely to remain the more appropriate solution.

The analysis presented herein suggests that the economic advantages of centralized helium refrigeration may emerge at a relatively modest scale, with cryogenic plants potentially becoming economically advantageous at cooling requirements as low as 30 W of equivalent cooling power at 4.5 K (assuming a 10-year lifetime). However, this threshold should not be considered universally applicable, as a plethora of assumptions was used in creating this estimate. For example, the equivalent 4.5 K refrigeration requirement per physical qubit significantly affects the overall cost of a centralized cryogenic system, as seen in Appendix 6. As a result, the economic crossover between distributed cryocoolers and centralized helium refrigeration may vary substantially between implementations.

In addition to potential improvements in efficiency, centralized cryogenic plants may offer advantages in terms of cooling power and cooldown time as larger quantities of 4.5 K refrigeration can potentially be delivered to individual cryostats than are currently achievable using pulse tube cryocoolers. This may become particularly significant if available 4.5 K cooling power becomes a limiting factor in the number of qubits that can be supported within a single dilution refrigerator [62,68]. Increasing the available 4.5 K cooling power could therefore enable larger quantum computing deployments with fewer cryostats, which would provide additional capital savings through reduced cryostat fabrication, installation, and associated infrastructure costs, along with savings associated with maintenance and operating costs[73].

A further opportunity for improving the economic and operational efficiency of centralized cryogenic infrastructure is the use of liquid cryogen storage to take advantage of variations in electricity availability and cost. As recommended in [80], liquid helium cryogenic plants and dilution refrigerator gas handling systems could potentially be operated more intensively during nighttime periods, when electricity may be less expensive and more readily available. The liquid helium produced during these periods could be temporarily stored in Dewars and subsequently supplied to quantum computing infrastructure during periods of higher electricity demand. Such an approach could provide an additional mechanism for reducing operating costs and a means of improving reliability with a reserve of liquid helium inventory.

Regardless of the precooling technology selected for future-generation, large-scale dilution refrigerators implementations, consideration should be given to recovering the so-called “waste heat” rejected by compressors near ambient temperatures. Relevant precedents include ESS, ITER, DESY, and FAIR, where heat rejected from screw compressor oil coolers is recovered for building heating and other site applications [171]. The recovery and utilization of this otherwise wasted heat could further improve the overall energy efficiency of quantum computing facilities and improve public relations.

Overall, no single cryogenic architecture is likely to be optimal across all implementations of quantum computers utilizing superconducting qubits. Rather, pulse tube cryocoolers and centralized liquid helium cryogenic plants occupy different regions of the deployment space. Pulse tube precooling systems offer simplicity, modularity, and suitability for smaller or distributed installations, whereas centralized helium cryogenic plants may provide increasing economic, cooling capacity, and energy efficiency advantages as the scale and concentration of cryogenic demand increase. As superconducting quantum systems continue scaling in size and complexity, the development and optimization of large-scale liquid helium cryogenic infrastructure may therefore become increasingly important.

Lastly, if centralized liquid helium cryogenic plant systems are pursued, Appendix 7 provides a non-exhaustive set of potential efficiency improvements for modified Claude cycle liquid helium cryogenic plant systems for consideration.

[73] As noted in [169], liquid helium cryogenic plant efficiency is optimal when a plant’s capacity is matched to the load it is cooling. If the plant is oversized, for whatever reason (such as for potential future cooling load increases), it is prudent to utilize a liquid helium cryogenic plant with the capability for high turndown from its design load. Systems capable of accomplishing this include, but are not limited to those employing the floating pressure process of [170].

## 13. Acknowledgements

This work was supported by the U.S. Department of Energy, Office of Science, National Quantum Information Science Research Centers, Superconducting Quantum Materials and Systems Center (SQMS), under Contract No. 89243024CSC000002. Fermilab is operated by Fermi Forward Discovery Group, LLC under Contract No. 89243024CSC000002 with the U.S. Department of Energy, Office of Science, Office of High Energy Physics. During the preparation of this work the authors used ChatGPT by Open AI and Gemini by Google in order to assist with research, grammar refinement and sentence drafting. After using these tools/services, the authors reviewed and edited the content as needed and the authors take full responsibility for the content of the published article. Additionally, the authors would like to thank the following colleagues for their assistance with this paper: Akanksha Apte (SLAC), Steve Dixon (Fermilab), Michael Geynisman (Fermilab), Tedd Ill (Fermilab/SQMS), Miguel Nunez (Fermilab), David McCollum (Oak Ridge National Laboratory), Burkhard Zinzius (Linde Kryotechnik), Lutz Decker (Linde Kryotechnik), Simon Crispel (Air Liquide), Florian Martin (Air Liquide), Loic Viguerie (Air Liquide), Yanyu Mu (Air Products), Gaurab Samanta (Air Products), Kyle Thompson (Maybell Quantum), Craig Crow (Colorado School of Mines).

## 14. Author Declarations: Conflict of Interest

David Kendellen is an employee of Maybell Quantum Industries which is developing the distributed cooling product of [31].

## 15. Author Contributions

**Grzegorz Tatkowski**: Conceptualization (lead), data curation (lead), formal analysis (lead), investigation (lead), methodology (lead), project administration (lead), resources (lead), supervision (lead), validation (lead), visualization (lead), writing – original draft (lead), writing – review & editing (lead). **Matthew Dubiel**: Conceptualization, data curation, investigation, methodology, resources, validation, visualization, writing – original draft (lead), writing – review & editing (lead). **Matthew Hollister**: Conceptualization, writing – review & editing. **David Kendellen**: Formal analysis, validation, visualization, writing – review & editing. **Benjamin Alldritt**: Investigation, validation, writing – review & editing. **Yao Lu**: Writing – review and editing, validation. **Yannis Pandiscas**: Investigation, writing – original draft, writing – review & editing. **Benjamin Hansen**: Writing – review and editing. **Akshay Murthy**: Conceptualization, writing – review and editing. **Richard Stanek**: Writing – review and editing. **Anna Grassellino**: Conceptualization, funding acquisition, writing – review and editing. **Sam Posen**: Conceptualization. **Mark Rosa**: Conceptualization, project administration, writing – review and editing.

# Appendix 1. Detailed Liquid Helium Cryogenic Plant Capital Cost Estimates

The economics of liquid helium cryogenic plants are supported by a well-established body of literature, including the landmark contributions of [55,172] and, more recently [173]. Generally, such cost estimates are inclusive of the warm helium compressor system and assume no liquid nitrogen precooling.

Per [173], the helium cryogenic plants procured for the International Thermonuclear Experimental Reactor (ITER) confirmed that the cost correlation developed in [38] remains applicable for conceptual cost estimates for helium cryogenic plants with refrigeration capacities from 0.01 to 29 kW at 4.5 K equivalent. In this context, the word “cost” refers to capital cost of the liquid helium cryogenic plant itself and is typically exclusive of expenditures associated with building infrastructure (including electrical, water and compressed air distribution systems), construction, installation, commissioning, control systems, spare major components, etc. When adjusting the estimates of [38,173] to $USD_{April,2026}$[30,74], the cost of a 4.5 K helium cryogenic plant built after the year 1997 with capacities ranging from 10 W to 30 kW becomes:

$$C[USD] = 4{,}291{,}540 \times (R[kW])^{0.63} \tag{8}$$

where $C[USD]$ is the refrigerator capital cost in $USD_{April,2026}$[30] and $R[kW]$ is the refrigeration power normalized to a temperature of 4.5 K.

Beyond the costs of the helium cryogenics plant itself, a comprehensive cost estimate must include supplemental expenses, some of which are substantial. Starting with the warm piping connecting infrastructure including compressors, cold boxes and inventory storage infrastructure to the helium cryogenics plant, a value of 10% of the cryogenic plant cost will be used herein per [174]. An additional 2% of the cost of the helium cryogenics plant is added to account for the cost of inventory storage [126], or roughly between 311 and 708 $USD_{April,2026}$[30] per kilogram of Helium stored [175]. Of note is that typically, large scale helium cryogenic systems employ limited ambient temperature storage due to design tradeoffs between storage capacity and storage cost. For example at the Large Hadron Collider at CERN, only roughly 50% of the total inventory is stored on-site with the remainder being “shuffled” “from the LHC to the market, in the framework of a ‘virtual storage’ type contract” [55]. A similar approach was also taken at SLAC’s LCLS-II [100,126].

Other, related infrastructure includes liquid nitrogen storage tanks[75], ODH systems, instrument air and inventory controls and will be assumed here as representing 2% of the cost of the cryogenic plant [174]. Costs associated with maintaining an inventory of spare parts for the cryogenic plants compressors, turbines and like equipment as well as any costs associated with test fixtures are estimated in [173] as being at 2% of the cost of the cryogenic plant in or in [55] as being 2.5% per year of the capital cost of the cryogenic plants compressor system; the former estimate will be used here. Additionally, the average value of 9% of the cost of a helium cryogenics plant (with corresponding 4.2% standard deviation) from [144,173,174,176] will be used as a control system cost for equipment external to the cryogenics plant.

Finally, the cost of a cryogenic distribution systems needs to be addressed. Reference [144] gives the cost of refrigeration as 60% of the cost of CERN’s future FCC-ee cryogenic system and the cost of distribution as an additional 28% of that same number[76]. Therefore, the cost of distribution is estimated as being roughly 47% of the cost of the future FCC-ee cryogenic plant(s). Another reference for the cost of cryogenic distribution systems comes from ITER[77] [177]. There, the cost of the cryoplant is 60,500 IUA (ITER Units of Account[78]) and the cost of cryolines plus cryodistribution components was 28.4 IUA. Thus, the cost of the latter two items is also approximately 47% of the cost of the cryoplant. Both of these figures are in-line with the smaller distribution system for the MICE experiment [179], where the cost of the distribution system was approximately 41% of the cost of the liquid helium refrigerator (including cold box, compressors, recovery systems and controls). These figures are also in-line with the “full power” version of the International Linear Collider [180], where the cost of cryogenic distribution was estimated as being 43% of the cost of the cryogenic plants. A slightly lower estimate for distribution costs however comes from the work of Fermilab’s Proton Intensity Upgrade Central Design Group [181], where it was estimated that a cryogenic distribution system would cost between 21 and 28% of the cost of a cryoplant for the relatively short 2 GeV Linac extension option downstream of PIP-II. In summary, a value of 40.5% of the cost of the liquid helium cryogenic plant will be used here, which is an average of the previous values (with corresponding standard deviation of 9.3%).

---

[74] Other methods for adjusting the estimates of [55,172] exist, such as the compiled index approach used by [144].

[75] This is still required for liquid nitrogen-cooled external purifiers and for instrument air redundancy during power outages.

A more accurate representation of cryogenic distribution system costs can be obtained once the system designers understand the sizes and lengths of all process piping. Then, cost estimates can be obtained by multiplying the equivalent cost of stainless steel piping at ambient temperature by the 10.5 to 13.3 factors given in [55][79]. Generally speaking, the cost of installed ambient temperature stainless steel piping for liquid helium cryogenic applications can be loosely approximated as being 500 $USD_{2026}$/m per [182][30,80], which establishes the cost of cryogenic piping as between 5,250 and 6,650 $USD_{2026}$/m. This aligns with the estimates of [144,183,184], which cite the costs of cryogenic transfer lines as being between 1,569 and 12,554 $USD_{2026}$/m[30].

---

[76] Note that the FCC baseline layout is a 91 km long circular tunnel [144]. The length of the cryogenic distribution system will therefore likely be orders of magnitude greater than those for the future quantum computing applications discussed herein.

[77] Again, this is for a cryogenic distribution system that is significantly longer than what will most likely be utilized for the future quantum computing applications discussed herein. Future quantum computing cryogenic distribution systems are likely to have more branches and, valves, vacuum breaks, etc. per unit area as compared to current accelerators per the preliminary flow schematics presented in [17].

[78] One IUA was equal to 1,000 January 1989 USD [178].

[79] This method does not include “singularities such as distribution boxes” [55].

[80] This assumes a nominal pipe size of 4 inch SCH 10 304 stainless steel in a “complex” configuration and pressures below 10 barg [182].

# Appendix 2. Detailed Evaluation of Liquid Helium Cryogenic Plant Distribution Losses

A liquid helium cryogenic plant needs to be oversized to account for distribution losses of cryogens from itself to the end user. As given previously, typically, on a heat leak per meter of vacuum insulated transfer line basis, a heat leak of 0.97 W/m can be achieved without active shield cooling whereas heat leaks as low as 0.04 W/m can be achieved when the thermal shield is actively cooled [109]. A summary of representative heat leaks to helium process piping on a per-meter-basis are given in Table 8.

| Cryogenic system | Measured or estimated? | Reference(s) | Number of total pipe circuits[81] | Shielding | LHe supply OD | GHe return OD | Heat leak to liquid helium supply piping [W/m] | Heat leak to shield piping [W/m] | Transfer line length [m] | 4.5 K cooling power [W] | Distribution losses [% of capacity] |
|---|---|---|---|---|---|---|---|---|---|---|---|
| cERL at KEK, High Performance line #1 | Estimated | [185,186] | 4 | LN2 | 17.3 | 34 | 0.1 | 0.7[82] | 100[82] | 600 | 15.4[82, 83] |
| CERN LEP 30° bend delivery line | Estimated | [187] | 2 | GHe (50 to 75 K) | 72 mm[84] | N/A | 0.35 | Unknown | 275 | N/A | N/A[85] |
| CERN LEP 30° bend recovery line | Estimated | [187] | 2 | GHe (50 to 75 K) | N/A | 100 mm[84] | 0.5[86] | Unknown | 275 | N/A | N/A[85] |
| CERN LHC QULA | Estimated | [188] | 4 | GHe (75 K) | 104 mm[87] | 154 mm[87] | 0.5[87] | 4.0[87] | <30 | N/A | N/A |

[81] This includes liquid nitrogen shield process piping, etc. but excludes the vacuum jacket and thermal shields.

[82] This length of piping was estimated by the authors of this work based on the following statement from [186]: “The heat load to the liquefied helium supply pipe is approximately 0.05 W/m; thus, we calculate it to be 0.1 W/m to be on the safe side. Specifically, the assumed heat load on the liquefied helium supply pipe is 10 W.”

[83] Estimated with [37].

[84] Note: This is the inner diameter.

[85] Not given here as there is no estimate of the heat leak to the shield piping in [187].

[86] Note: This is actually the heat load per unit length for the cold helium gas recovery line.

[87] The LHe supply pipe is “C,” the cold helium return line is “D” and the pipe coupled to the thermal shield is “F” per [188].

| | | | | | | | | | | | |
|---|---|---|---|---|---|---|---|---|---|---|---|
| CERN LHC QULC | Estimated | [188] | 3 | GHe (20 K) | 48.3 mm[88] | 255 mm[88] | 0.5[88] | 4.0[88] | <30 | N/A | N/A |
| Cryofab CFHT (flexible) | Estimated | [189] | 1 | MLI-only | 25.4 mm[89] | N/A | 1.36 | N/A | N/A | N/A | N/A |
| DAΦNE | Estimated | [190] | 4 | GHe (70 to 80 K) | Unknown | Unknown | 0.22 | 1.5 | N/A | N/A | N/A |
| HERA | Measured | [191,184,192,183] | 4 | GHe (40 to 80 K) | 60 mm | 140 mm | 0.13 to 0.16 | 0.744 to 1.095 | N/A | N/A | N/A |
| KATRIN at TLK | Measured | [193] | 8 | LN2 | 12 mm[90] | 1x 28 mm<br>1x 44.5 mm | 0.35 | N/A | 40 | 450 | 3.1[91] |
| KEK main transfer line | Measured | [194] | 4 | LN2 | JIS 10A[92] | JIS 20A[92] | 0.1 | N/A | N/A | N/A | N/A |
| LHC vertical transfer lines at CERN | Estimated | [195] | 4 | GHe (75 K) | 104 mm[93] | 154 mm[93] | 0.042[93] | 1.315[93] | 90 to 190 (4x lines total) | N/A | N/A |
| MCL for NSRRC at TPS | Measured | [196] | 4 | LN2 | 26.67 | Unknown | 0.045 | Unknown | 178 | 642 | 6.7[94] |
| QXL for HL-LHC at CERN | Estimated | [197] | 5 | GHe (60 to 80 K) | DN65[95] | DN125 to DN200 | 0.1 | 0.5 to 3.0 | 1,500 | N/A | N/A |
| SHINE CTL #1 at SARI | Measured | [198] | 6 | GHe (55 K) | DN40 | 1x DN40<br>1x DN125 | 0.29[96] | 2.94 | 8.2 | N/A | N/A |
| SHINE CTL #2 at SARI | Measured | [198] | 5 | GHe (55 K) | DN50 | 1x DN50<br>1x DN250 | 0.41[96] | 4.3 | 4.9 | N/A | N/A |
| SHINE CTL #3 at SARI | Measured | [198] | 6 | GHe (55 K) | DN65 | DN65<br>1x DN350 | 0.23[96] | 1.52 | 13 | N/A | N/A |

[88] The LHe supply pipe is “C,” the cold helium return line is “B” and the pipe coupled to the thermal shield is “D” per [188].

[89] This dimension is the inner diameter of the process flexible hose.

[90] The LHe supply pipe is “A,” the cold helium return lines (used below 100 K) are “C” and “D,” the thermal shield supply lines are “I” per [193].

[91] This number was estimated by the authors of this work based on the heat leak per meter times the length of the transfer line given.

[92] Estimated by the authors of this work from figures provided in [194].

[93] The LHe supply pipe is “C,” the cold helium return line is “D” and the pipe coupled to the thermal shield is “F” per [195].

[94] This was calculated using the estimates given in [196].

[95] The LHe supply pipe is “C,” the cold helium return line is “D,” the thermal shield supply line is “$E_H$” and the thermal shield return line is “$F_H$” per [197].

[96] This accounts for both the nominally 2 K and nominally 4 K process piping heat loads per meter from [198], scaled to 4.5 K using [37].

| | | | | | | | | | | | |
|---|---|---|---|---|---|---|---|---|---|---|---|
| Technische Universitaet Dresden (flexible) | Measured | [109] | 1 | MLI-only | 6.2 mm[89] | N/A | 1.2 | N/A | N/A | N/A | N/A |
| Tevatron at Fermilab | Measured | [199] | 2 | LN2 | 48.3 mm | N/A | 0.033 | 0.51 | 6,250 | N/A | N/A |
| XFEL/AMTF | Estimated | [200,201] | 4 | GHe (40 to 80 K) | 60.3 mm | 88.9 mm | 0.15 | 1.5 | 167 | 2,612[83] | 10.6[91,83] |

Table 8: Estimates of transfer line heat leaks to helium circuits near 4.5 K.

Translating such per-meter-basis process piping heat leaks into a quantum computing-specific oversizing factor is challenging, given the plethora of experiments which liquid helium cryogenic plants have typically supported, from small-scale laboratory systems to large particle accelerators and nuclear fusion mega-projects such as ITER; nonetheless, this is attempted here. To start, Table 8 has four data points - KATRIN at TLK, cERL at KEK High Performance line #1, MCL for NSRRC at TPS and lastly, XFEL/AMTF with transfer line losses representing 3.1%, 15.4%, 6.7% and 10.6%, respectively, of plant capacity.

Further approximations can be made, starting with the RAON accelerator. Its cryogenic system consists of two liquid helium cryogenic plants with a combined capacity of 17.1 kW of equivalent cooling power at 4.5 K [154]. Additionally, its cryogenic distribution system has an overall length of approximately 950 m [154]. Assuming that the cryogenic distribution system has a 0.5 W/m heat leak to its 4.5 K helium piping (this was the design basis for RAON’s main transfer line in its helium distribution system prototype test [202]) and a thermal shield[99] heat load of 2.0 $W/m^2$, the aforementioned length of cryogenic distribution system would have a corresponding equivalent 4.5 K heat load [37] of 657 W or just 3.8% of the combined equivalent 4.5 K cooling power of both cryogenic plants.

Performing a similar analysis for the two transfer lines associated with the helium refrigerator at interaction point 2 of the Large Electron–Positron Collider (LEP) at CERN, a result of the distribution losses accounting for 8.1% of the liquid helium cryogenic plant’s capacity was obtained. In this example, the plant has a capacity of 6 kW at 4.5 K [187] and the 4.5 K process pipes were guaranteed to have head loads not exceeding 436 W. In addition, it was assumed that the 550 m long, 180 mm diameter thermal shield (assumed as operating at 50 K) has a corresponding 0.5 W/m heat load, which was scaled to 4.5 K using [37]. These LEP results are similar to CERN’s LHC distribution system. Reference [203] contains tabulated heat loads for the LHC on a per-sector basis. Globally, the distribution heat inleaks represent 8.1% of the summed per-sector installed refrigeration capacity when all heat loads and plant capacities are normalized to 4.5 K [37].

Additional data points can be taken for ITER’s cryogenic system [204,205]. There, distribution heat loads plus cold circulator heat loads (omitting the 15% heat load associated with the cold compressors) sum to 20% of the plant’s capacity. These distribution losses can be expressed on a per-unit-length basis, noting that at ITER, the combined length of “complex cryolines” (four to seven process pipes within a single vacuum jacket) and regular “cryolines” (one to three process pipes within a single vacuum jacket) sums to 5.2 km [206,207]. The result is a per-unit-length distribution loss of roughly 3.85% of the cryogenic plants capacity per kilometer of vacuum insulated transfer lines.

[99] Assumed as having an outside diameter of 400 mm and operating at 50 K.

Another point comes from the Technical Design Report of the European X-Ray Free-Electron Laser [114]. There, the main linac distribution and injector distribution heat loads sum to approximately 18.4% of the equivalent 4.5 K capacity of the associated refrigerator [37]. The final point for this analysis comes from PIP-II, where the combined steady state heat load budgets for the cryogenic distribution system [208] are scaled to 4.5 K with [37] and contrasted against the combined plant capacity [209], again scaled to 4.5 K [37]. The result of this analysis is that at PIP-II, the cryogenic distribution system heat loads account for only 1.9% of the capacity of the liquid helium cryogenic plant.

The average of these distribution losses is 6.8% with a standard deviation of 6.8%. However, such distribution losses are for systems with long transfer lines with relatively little valves, vacuum breaks, etc. Per [210–212], cryogenic distribution systems for quantum computing may look like those developed for SPIRAL2[100] and TARLA, with valve boxes adjacent to each individual experimental cryostat. More specifically, in such SPIRAL2 and TARLA-esque systems, distribution losses are expected to be a much higher percentage of the cryogenic plant’s capacity, with 25% being estimated for SPIRAL2 [214] and 20% for TARLA [211]. This is more in-line with the assumed 30% distribution losses for quantum systems utilizing a centralized liquid helium cryogenic system per [211].

To validate these assumptions, a simplified analysis was done with a Bluefors KIDE dilution refrigerator and an assumed cryogenic transfer line. Per [215], the KIDE cryostat itself is 2.5 m in diameter. Its accompanying gas handling systems were estimated[101] as having a footprint of 0.5 m by 1.25 m. Additionally, 0.75 m of clearance was added to all sides of the deployment as well as a 1.25 m wide aisle between the KIDE system itself and its accompanying gas handling systems, as seen in in Figure 4. Thus, the shortest length of transfer line which traverses the overall footprint of the single KIDE system is 4 m, or the total vertical length of the layout given in Figure 4. Next, it was assumed that the cryogenic transfer line accommodates process piping at two precooling stage temperatures, one at 40 K and the other at 4.5 K. Further, it was assumed that each precooling stage has two accompanying isolation valves per footprint seen in in Figure 4, plus an additional 40 K valve simulating any additional heat loads due to vacuum breaks – in total, five cryogenic valves are assumed per KIDE system. These valves were assumed as adding 0.5 W of additional heat load into the system, per valve [217]. Lastly, it was assumed that the transfer line losses themselves were 1 W/m at 40 K and 0.1 W/m at 4.5 K, based on data presented in Table 8. If no valves were assumed in the footprint of Figure 4, the transfer line would have an equivalent 4.5 K heat load of 0.44 W (per 4 m length) [37]. Adding the valves increases the equivalent 4.5 K heat load [37] by a factor of 3.6. Adjusting the previous 6.8% distribution loss estimate by the average of the distribution losses of SPIRAL2 [214], TARLA [211], what Air Liquide estimate in [211], and the herein-developed Bluefors KIDE estimates, a final distribution loss figure of 24.9% is obtained. This figure will be used in the development of Equation (3).

---

[100] For reference, this is a 1,300 W equivalent refrigeration power at 4.5 K system [213].

[101] This was done using the known dimensions of the Cryomech CPA1114 cryocooler compressor [36] and using those dimensions to estimate the size of the gas handling system as seen in the layout drawing of [216].

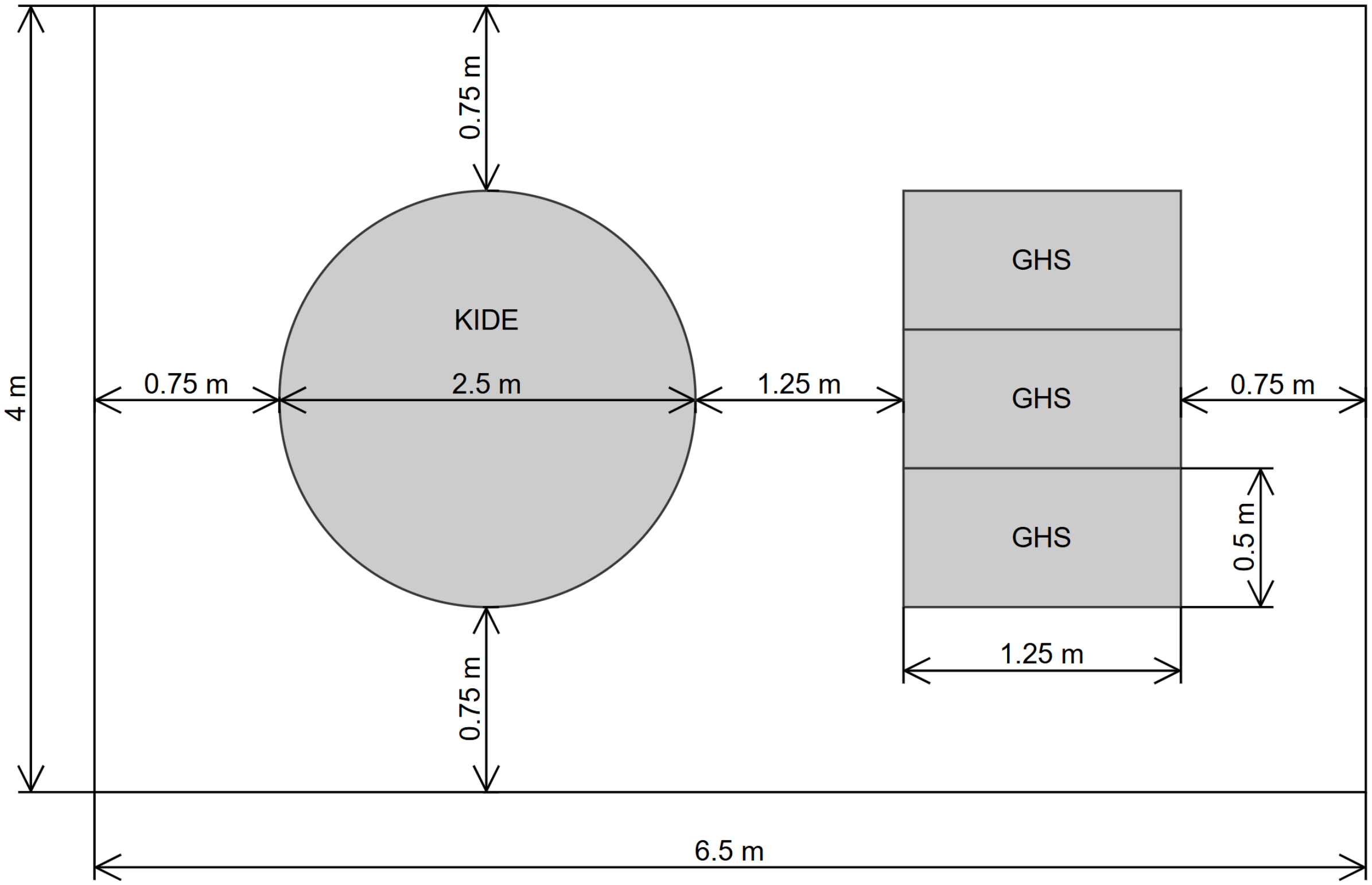

Figure 4: Assumed Bluefors KIDE system layout (not to scale).

# Appendix 3. Detailed Cryocooler Capital Cost Estimates

The basis of Equation (4) comes from [38], which developed cost estimates for GM and pulse tube type cryocoolers built after the year 1997 with refrigeration capacities from 0.1 to 10 W at 4.2 K. These cost estimates, adjusted for inflation and base temperature are[102]:

$$C[USD] = 56{,}730 \times (r[W])^{0.38} \tag{9}$$

where $C[USD]$ is the cryocooler capital cost in $USD_{April,2026}$[30] and $r[W]$ is the refrigeration power normalized to a temperature of 4.5 K [37]. In addition to Equation (9), references [218,219] give a cost of 492,000 USD for eight total cryocoolers with compressors. Six of these cryocoolers were Cryomech PT420’s and the remaining two were Cryomech PT425’s. Normalizing the cooling powers of both the Cryomech PT420 [86] and the PT425 [36] to 4.5 K with [37] (noting that the PT425 has approximately 1.35 times as much equivalent 4.5 K cooling power as the PT420), an estimate of cost per specific cryocooler is obtained. Adjusted for inflation to $USD_{April,2026}$, a PT420 cryocooler is estimated as costing 91,200 $USD_{April,2026}$[30] and a PT425 cryocooler is estimated as costing 123,130 $USD_{April,2026}$[30], per the data of [218,219]. These estimates fall above those predicted by Equation (9) by roughly 20.3% and 44.9%, respectively.

In another reference, [220], the cost of a Cryomech PT420 cryocooler is on the order of 80,750 $USD_{April,2026}$[30]. This same cryocooler is approximately 91,400 $USD_{April,2026}$[30] in reference [221]. These costs are above those predicted by Equation (9) by 6.5% and 20.6%, respectively. On the other hand, the cost of a Cryomech PT420 with remote motor option[103] is estimated as 91,300 $USD_{April,2026}$[30] in [222]. This cost is 20.4% higher than that predicted by Equation (9), and comparable to that from [221]. To compensate for these deviations, Equation (9)’s coefficient is increased by the average of the previously given cost discrepancies, 22.5% (with a standard deviation of 13.9%), which results in Equation (4).

[102] This equation does not account for the costs of flexible thermal linkages, bellows or any other associated parts typically used to affix pulse tube cryocoolers to dilution refrigerators.

[103] A cryocooler with the remote motor option is generally more expensive than the equivalent pulse tube without such an option.

# Appendix 4. Building Cost Difference Estimates Between Distributed Cryocoolers and Liquid Helium Cryogenic Plants

An estimate of building costs differences (shell only) when switching from a network of distributed cryocoolers to a liquid helium cryogenic plant system is attempted here[104]. This analysis will not include supplementary building space required for the additional electrical infrastructure and chilled water systems required for the distributed network of cryocoolers. For continuity, the cryocooler used in the analysis will again be the Cryomech PT425-RM, which utilizes Cryomech’s CPA1114 compressor with 24 inch by 24 inch by 31 inch high dimensions and a 420 pound weight [36]. For this analysis, each dimension of the compressor will be increased by 35% to account for the electrical, water and other connections required for cryocooler functioning. Additionally, it will be assumed that the cryocoolers compressors can be “stacked” on a selective rack system using 5 inch tall roll formed beams [36], similar to what was done in [223]. It is further assumed that the height of such rack system is such that it fits within the 27 foot overhead crane hook height limit of Fermilab’s PIP-II warm compressor and cold box rooms [224]. This results in the ability of approximately seven cryocoolers compressors being “stacked” per given floor area. Such “stacks” of compressors are then grouped in sets of five (horizontally) on storage racks. Each bank of seven high by five wide cryocooler compressors is now referred to as a "building block," whose span is 168 inches. These “building blocks” are grouped and separated by aisles of 52 inches to accommodate an order picker [225], which aids in routine cryocooler compressor servicing and access. It was also assumed that a 12-foot wide "turn-around" area is needed at the end of each aisle for order picker maneuvering, amongst other things. These assumptions are presented graphically in Figure 5.

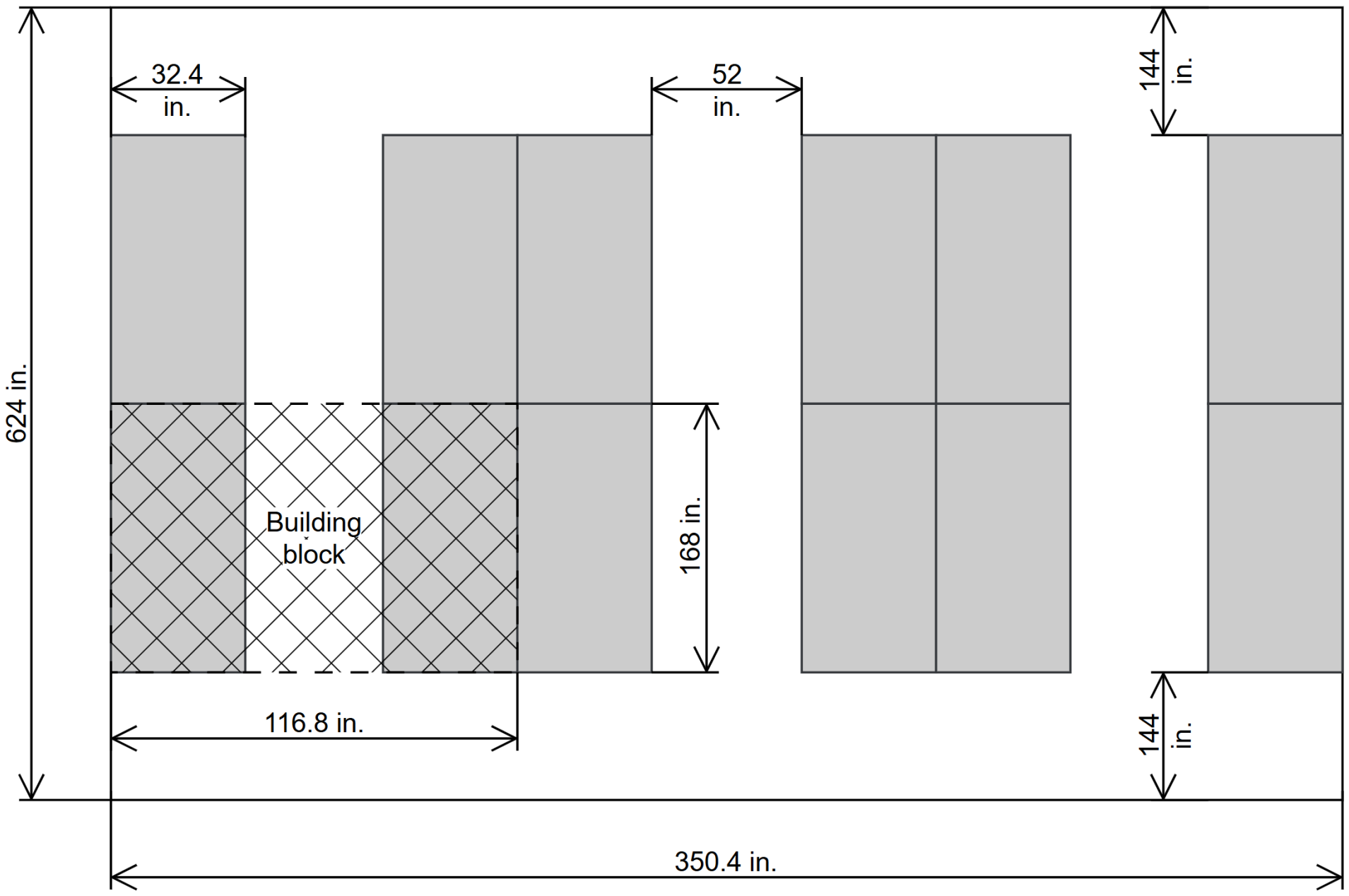

Figure 5: Assumed cryocooler compressor room layout (not to scale).

[104] Per Table 9 in [157], estimates for the PIP-II cryogenic plant building at Fermilab were between 41 and 56% of the cost of the cryogenic plant.

The result of this analysis is that a room with the exterior dimensions of Figure 5 will be able to accommodate 420 Cryomech CPA1114 compressors in a floor area of 141 square meters[105] (this amount of cryocoolers represents approximately 2,870 W of equivalent cooling power at 4.5 K [36,37]). Using the combined equivalent cooling power of both cryocooler stages normalized to 4.5 K [36,37], a floor area per equivalent Watt of cooling power at 4.5 K of 49.1 $m^2$ per kW at 4.5 K is obtained for the Cryomech PT425-RM.

Conversely, an attempt to quantify the floor space required per equivalent Watt of cooling power at 4.5 K for liquid helium cryogenic plants was done in Table 9. There, the average floor space required per equivalent Watt of cooling power at 4.5 K is 67.0 $m^2$ per kW. This is approximately 36.3% higher than the distributed Cryomech PT425-RM cryocoolers with a corresponding standard deviation of 46.9%, which highlights the wide range of floor area required per equivalent Watt of cooling power at 4.5 K for liquid helium cryogenic plants. One important consideration is that the majority of liquid helium cryogenic plants given in Table 9 are capable of operation near 2 K. Generally, this requires additional infrastructure, such as an extra 2 K cold box with staged cold compressor(s) as done at LCLC-II [226], a hybrid cold compression/warm sub-atmospheric compression system as done at Fermilab’s CMTF [227] and ESS’s ACCP [228,229] or a system solely relying on warm sub-atmospheric compressors (noted to take up the largest footprint [103,230]). Given the aforementioned high standard deviation of floor space required per equivalent Watt of cooling power at 4.5 K for liquid helium cryogenic plants along with the additional footprint considerations for systems operating near 2 K, it will be assumed here that the breakeven point for building cost differences between cryocoolers and liquid helium cryogenic plants is at 2.5 kW of equivalent cooling power at 4.5 K. Using a linear interpolation from this point to ITER’s required floor area per equivalent 4.5 K W of cooling power from Table 9, it can be concluded that no appreciable building cost difference exists between the distributed cryocoolers and an equivalent liquid helium cryogenic plant when equivalent cooling powers at 4.5 K range between 500 and 10,000 W.

| Cryogenic system | Equivalent 4.5 K cooling power [kW] | Total building size [$m^2$] | Footprint per equivalent 4.5 K cooling power [$m^2$/kW] | Is LHe cryogenic plant 2 K capable? | Percent change from cryocooler | Reference(s) |
| --- | --- | --- | --- | --- | --- | --- |
| ITER | 155.0 | 8,100 | 26.1 | No | -46.8% | [173,231] |
| LCLS-II at SLAC | 18.0 | 1,900[106] | 52.8 | Yes | 7.4% | [126] |
| MYRRHA | 14.3 | 1,800 | 63.8 | Yes | 29.8% | [110] |
| CMTF at Fermilab | 2.2 | 280[107] | 64.3 | Yes | 30.8% | [232,233] |

[105] Note, this square footage is likely comparable to the cryocooler compressor room size required for the IBM Blue Jay, according to the assumptions made herein.

[106] This building does not contain oil removal vessels, 300 to 80 K cold boxes, LN2 and GHe storage tanks, purifier vessel(s), electrical switchyard and cooling water systems [126].

[107] Note that [232,233] gives the compressor room dimensions, shared between two facilities, CMTF and NML, as 4,000 square feet. This figure was divided by two to account for the sharing of resources between

| | | | | | | |
|---|---|---|---|---|---|---|
| SPL II | 15.8 | 2,650 | 83.9 | Yes | 70.7% | [234] |
| ESS ACCP | 9.3 | 1,650 | 84.2 | Yes | 71.3% | [228,229] |
| European XFEL | 14.3 | 2,300 | 93.8 | Yes | 91.0% | [110,235] |

Table 9: Cost comparison between assumed small and large fully fault-tolerant quantum computers.

However, if a redundant liquid helium cryogenic plant is used, the supplemental building costs need to be assessed. Two approaches will be used here, the first of which uses data gathered for conventional data centers. There, the weighted average cost of data center land in the United States, through October 2024, was 60.17 $USD_{April,2026}$[30] per square meter [236], and the cost of conventional data center construction ranges from 5,121.87 to 32,291.73 $USD_{April,2026}$[30] per square meter [96,237,238][30]. Converting these costs using the previously deduced floor area per equivalent Watt of cooling power at 4.5 K for the Cryomech PT425-RM yields a building cost of roughly 9,283,000 $USD_{April,2026}$[30] per equivalent kW of cooling power at 4.5 K. The second approach involves utilizing the data of LCLC-II [126], where 55% of the 110,000,000 USD budget accounted for building construction, electrical and cooling water infrastructure, and installation. On a per floor area basis, these costs are 34,416.66 $USD_{April,2026}$ per square meter[30] and on a per equivalent kW of cooling power at 4.5 K, these costs are roughly 1,816,000 $USD_{April,2026}$[30] per equivalent kW of cooling power at 4.5 K. Using the lower of these two values yields Equation (10), where, per previous convention, $R[kW]$ is the redundant liquid helium cryogenic plant’s cooling capacity normalized to a temperature of 4.5 K and $C_{building}$ is the supplemental building construction and infrastructure costs associated with the redundant liquid helium cryogenic plant.

$$C_{building}[USD] = 1,816,000 \times R[kW] \tag{10}$$

---

CMTF and NML, and then 2,000 square feet was added to this number as an approximation of the space required for the cold box, LHe storage Dewar, etc.

# Appendix 5. Electrical Infrastructure Cost Estimates for Cryocooler-Based Systems

A preliminary cost estimate for the electrical infrastructure required to support a small to mid-sized bank of cryocoolers is developed here. Using Figure 6 as a representation of an electrical distribution system based on experience at Fermilab, Colorado School of Mines and [239,240], it was estimated that a repeated power module system for 44 Cryomech PT425-RM [36] cryocoolers would have a total installed cost of 454,000 $USD_{April,2026}$ if backup generators were excluded and 774,000 $USD_{April,2026}$ if backup generators were included[108]. Per cryocooler, these installed costs are approximately $10,000 and $18,000, respectively.

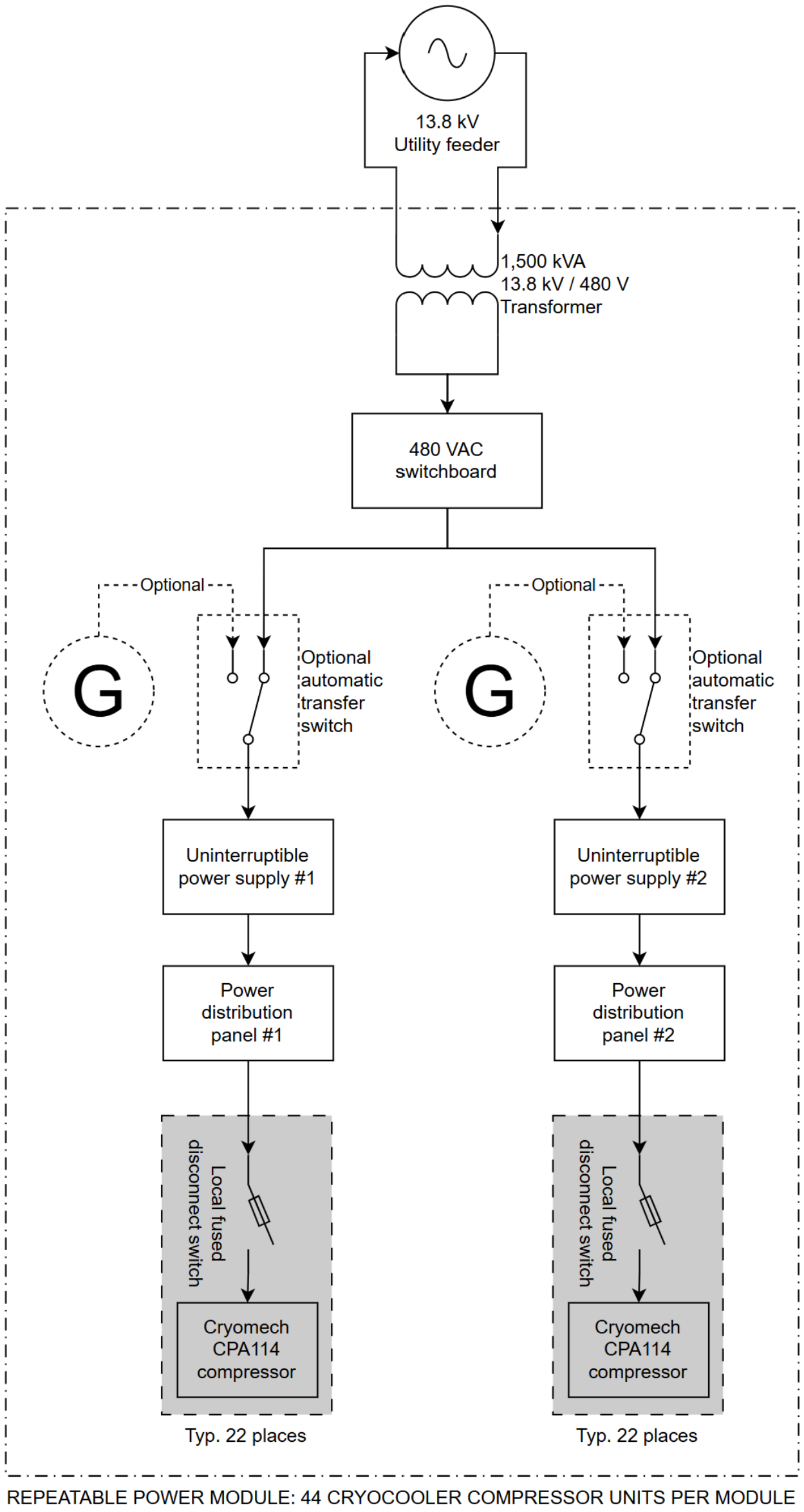

Figure 6: Hypothetical electrical distribution infrastructure for a system consisting of 44 distributed cryocoolers (not to scale).

[108] Some factors not taken into consideration include concrete foundations for larger equipment, natural gas (or other) distribution systems for the backup generators, exhaust monitoring equipment, etc.

## Appendix 6. Sensitivity Analysis

The conclusions presented in this work depend, in part, on assumptions regarding various input parameters. To assess the sensitivity of the resulting present-value life-cycle costs to variations in these parameters, a sensitivity analysis was performed using a tornado diagram-based approach [241]. The variables considered, their corresponding baseline values, low and high values, and the equations used to calculate capital and operational expenditures are summarized in Table 10. The corresponding present-value life-cycle costs were then calculated using Equation (7).

| Variable | Unit | Baseline | Low | High | CAPEX | OPEX |
|---|---|---|---|---|---|---|
| Cryoplant upfront costs | % | 100 | 80 | 120 | $X \cdot 4{,}291{,}540 \cdot 1.66 \cdot \left(1 + \frac{24.9 \cdot 1.5}{100}\right)^{0.63} \cdot (R[kW])^{0.63}$ | $C_{electricity} \cdot 8{,}760 \cdot 316.11 \cdot R[kW] \cdot \left(1 + \frac{24.9 \cdot 1.5}{100}\right) \cdot \left(\left(R[kW] \cdot \left(1 + \frac{24.9 \cdot 1.5}{100}\right)\right)^{-0.25} \cdot \left(1 + \frac{1}{COP_{H2O}}\right)\right)$ |
| Cryoplant electricity costs | USD | 0.135 | 0.108 | 0.162 | $4{,}291{,}540 \cdot 1.66 \cdot \left(1 + \frac{24.9 \cdot 1.5}{100}\right)^{0.63} \cdot (R[kW])^{0.63}$ | $X \cdot 8{,}760 \cdot 316.11 \cdot R[kW] \cdot \left(1 + \frac{24.9 \cdot 1.5}{100}\right) \cdot \left(\left(R[kW] \cdot \left(1 + \frac{24.9 \cdot 1.5}{100}\right)\right)^{-0.25} \cdot \left(1 + \frac{1}{COP_{H2O}}\right)\right)$ |
| Cryoplant water chiller COP[109] | N/A | 7.0 | 8.4 | 5.6 | Same as cryoplant electricity costs | $C_{electricity} \cdot 8{,}760 \cdot 316.11 \cdot R[kW] \cdot \left(1 + \frac{24.9 \cdot 1.5}{100}\right) \cdot \left(\left(R[kW] \cdot \left(1 + \frac{24.9 \cdot 1.5}{100}\right)\right)^{-0.25} \cdot \left(1 + \frac{1}{X}\right)\right)$ |

[109] CAPEX for this case is assumed to independent of efficiency, consistent with [38,173].

| | | | | | | |
|---|---|---|---|---|---|---|
| Cryoplant 1/COP[109] | % | 100 | 80 | 120 | Same as cryoplant electricity costs | $C_{electricity} \cdot 8{,}760 \cdot X \cdot 316.11 \cdot R[kW] \cdot \left(1 + \frac{24.9 \cdot 1.5}{100}\right) \cdot \left(\left(R[kW] \cdot \left(1 + \frac{24.9 \cdot 1.5}{100}\right)\right)^{-0.25} \cdot \left(1 + \frac{1}{COP_{H2O}}\right)\right)$ |
| Cryoplant costs w/ variable discount rate | % | 3 | 10 | 1 | Same as cryoplant electricity costs | Same as cryoplant upfront costs |
| Cryoplant additional capital expenditure costs | % | 64 | 40 | 80 | $4{,}291{,}540 \cdot \left(1 + \frac{X}{100}\right) \cdot \left(1 + \frac{24.9 \cdot 1.5}{100}\right)^{0.63} \cdot (R[kW])^{0.63}$ | Same as cryoplant upfront costs |
| Cryoplant distribution losses | % | 24.9 | 10 | 50 | $4{,}291{,}540 \cdot 1.66 \cdot \left(1 + \frac{X \cdot 1.5}{100}\right)^{0.63} \cdot (R[kW])^{0.63}$ | $C_{electricity} \cdot 8{,}760 \cdot 316.11 \cdot R[kW] \cdot \left(1 + \frac{X \cdot 1.5}{100}\right) \cdot \left(\left(R[kW] \cdot \left(1 + \frac{X \cdot 1.5}{100}\right)\right)^{-0.25} \cdot \left(1 + \frac{1}{COP_{H2O}}\right)\right)$ |
| Cryoplant overcapacity factor | N/A | 1.5 | 1.0 | 2.0 | $4{,}291{,}540 \cdot 1.66 \cdot \left(1 + \frac{24.9 \cdot X}{100}\right)^{0.63} \cdot (R[kW])^{0.63}$ | $C_{electricity} \cdot 8{,}760 \cdot 316.11 \cdot R[kW] \cdot \left(1 + \frac{24.9 \cdot X}{100}\right) \cdot \left(\left(R[kW] \cdot \left(1 + \frac{24.9 \cdot X}{100}\right)\right)^{-0.25} \cdot \left(1 + \frac{1}{COP_{H2O}}\right)\right)$ |
| Cryoplant W/qubit @ precooling #2 stage | mW/qubit | 11.2 | 5.6 | 22.3 | $\left(\frac{28.9 - 11.2 + X}{28.9}\right) \cdot 4{,}291{,}540 \cdot 1.66 \cdot \left(1 + \frac{24.9 \cdot 1.5}{100}\right)^{0.63} \cdot \left(R[kW] \cdot \left(\frac{28.9 - 11.2 + X}{28.9}\right)\right)^{0.63}$ | $C_{electricity} \cdot 8{,}760 \cdot 316.11 \cdot R[kW] \cdot \left(1 + \frac{24.9 \cdot 1.5}{100}\right) \cdot \left(\frac{28.9 - 11.2 + X}{28.9}\right) \cdot \left(\left(R[kW] \cdot \left(1 + \frac{24.9 \cdot 1.5}{100}\right) \cdot \left(\frac{28.9 - 11.2 + X}{28.9}\right)\right)^{-0.25} \cdot \left(1 + \frac{1}{COP_{H2O}}\right)\right)$ |
| Cryoplant W/qubit @ precooling #1 stage | mW/qubit | 14.6 | 7.3 | 29.2 | $\left(\frac{28.9 - 14.6 + X}{28.9}\right) \cdot 4{,}291{,}540 \cdot 1.66 \cdot \left(1 + \frac{24.9 \cdot 1.5}{100}\right)^{0.63} \cdot \left(R[kW] \cdot \left(\frac{28.9 - 14.6 + X}{28.9}\right)\right)^{0.63}$ | $C_{electricity} \cdot 8{,}760 \cdot 316.11 \cdot R[kW] \cdot \left(1 + \frac{24.9 \cdot 1.5}{100}\right) \cdot \left(\frac{28.9 - 14.6 + X}{28.9}\right) \cdot \left(\left(R[kW] \cdot \left(1 + \frac{24.9 \cdot 1.5}{100}\right) \cdot \left(\frac{28.9 - 14.6 + X}{28.9}\right)\right)^{-0.25} \cdot \left(1 + \frac{1}{COP_{H2O}}\right)\right)$ |
| Cryoplant precooling #1 stage temperature | K | 40 | 60 | 20 | $\left(\frac{28.9-14.6+\left(14.6\cdot\left(\frac{4.5}{300-4.5}\right)\cdot\left(\frac{300-X}{X}\right)\right)}{28.9}\right)\cdot 4{,}291{,}540\cdot 1.66\cdot\left(1+\frac{24.9\cdot 1.5}{100}\right)^{0.63}\cdot\left(R[kW]\cdot\left(\frac{28.9-14.6+\left(14.6\cdot\left(\frac{4.5}{300-4.5}\right)\cdot\left(\frac{300-X}{X}\right)\right)}{28.9}\right)\right)^{0.63}$ | $C_{electricity}\cdot 8{,}760\cdot 316.11\cdot R[kW]\cdot\left(1+\frac{24.9\cdot 1.5}{100}\right)\cdot\left(\frac{28.9-14.6+\left(14.6\cdot\left(\frac{4.5}{300-4.5}\right)\cdot\left(\frac{300-X}{X}\right)\right)}{28.9}\right)\cdot\left(\left(R[kW]\cdot\left(1+\frac{24.9\cdot 1.5}{100}\right)\cdot\left(\frac{28.9-14.6+\left(14.6\cdot\left(\frac{4.5}{300-4.5}\right)\cdot\left(\frac{300-X}{X}\right)\right)}{28.9}\right)\right)^{-0.25}\cdot\left(1+\frac{1}{COP_{H2O}}\right)\right)$ |
| Cryoplant $^3He$ condensation W/qubit | mW/qubit | 3.1 | 0.3 | 12.5 | $\left(\frac{28.9 - 3.1 + X}{28.9}\right) \cdot 4,291,540 \cdot 1.66 \cdot \left(1 + \frac{24.9 \cdot 1.5}{100}\right)^{0.63} \cdot \left(R[kW] \cdot \left(\frac{28.9 - 3.1 + X}{28.9}\right)\right)^{0.63}$ | $C_{electricity} \cdot 8,760 \cdot 316.11 \cdot R[kW] \cdot \left(1 + \frac{24.9 \cdot 1.5}{100}\right) \cdot \left(\frac{28.9 - 3.1 + X}{28.9}\right) \cdot \left(\left(R[kW] \cdot \left(1 + \frac{24.9 \cdot 1.5}{100}\right) \cdot \left(\frac{28.9 - 3.1 + X}{28.9}\right)\right)^{-0.25} \cdot \left(1 + \frac{1}{COP_{H2O}}\right)\right)$ |
| Cryocooler upfront costs | % | 100 | 75 | 100 | $X \cdot \frac{r[W]}{6.84\,[W_{4.5\,K\,equiv}]} \cdot 69,520 \cdot \left(6.84\,[W_{4.5\,K\,equiv}]\right)^{0.38} + 151,000 \cdot \frac{r[W]}{1,000}$ | $C_{electricity} \cdot 8,760 \cdot 1,902 \cdot \frac{r[W]}{1,000} \cdot \left(1 + \frac{1}{COP_{H2O}}\right)$ |
| Cryocooler electricity costs | USD | 0.135 | 0.108 | 0.162 | $\frac{r[W]}{6.84\,[W_{4.5\,K\,equiv}]} \cdot 69,520 \cdot \left(6.84\,[W_{4.5\,K\,equiv}]\right)^{0.38} + 151,000 \cdot \frac{r[W]}{1,000}$ | $X \cdot 8,760 \cdot 1,902 \cdot \frac{r[W]}{1,000} \cdot \left(1 + \frac{1}{COP_{H2O}}\right)$ |
| Cryocooler water chiller upfront costs | $/kW @ 4.5 K | 151,000 | 113,250 | 188,750 | $\frac{r[W]}{6.84\,[W_{4.5\,K\,equiv}]} \cdot 69,520 \cdot \left(6.84\,[W_{4.5\,K\,equiv}]\right)^{0.38} + X \cdot \frac{r[W]}{1,000}$ | Same as cryocooler upfront costs |
| Cryocooler water chiller COP[109] | N/A | 7.0 | 8.4 | 5.6 | $\frac{r[W]}{6.84\,[W_{4.5\,K\,equiv}]} \cdot 69,520 \cdot \left(6.84\,[W_{4.5\,K\,equiv}]\right)^{0.38} + 151,000 \cdot \left(1 - \frac{X - 7.0}{7.0}\right) \cdot \frac{r[W]}{1,000}$ | $C_{electricity} \cdot 8,760 \cdot 1,902 \cdot \frac{r[W]}{1,000} \cdot \left(1 + \frac{1}{X}\right)$ |
| Cryocooler 1/COP[110] | N/A | 1,902 | 1,426 | 2,377 | $\frac{r[W]}{6.84\,[W_{4.5\,K\,equiv}]} \cdot 69,520 \cdot \left(6.84\,[W_{4.5\,K\,equiv}]\right)^{0.38} + 151,000 \cdot \frac{X}{1,902} \cdot \frac{r[W]}{1,000}$ | $C_{electricity} \cdot 8,760 \cdot X \cdot \frac{r[W]}{1,000} \cdot \left(1 + \frac{1}{COP_{H2O}}\right)$ |
| Cryocooler costs w/ variable discount rate | % | 3 | 10 | 1 | Same as cryocooler electricity costs | Same as cryocooler upfront costs |

[110] As with liquid helium cryogenic plants, the CAPEX is not assumed vary with efficiency, consistent with [38]; however, the discrepancy in chilled water costs is assumed to vary with efficiency.

| | | | | | | |
|---|---|---|---|---|---|---|
| Cryocooler W/qubit @ precooling #1 stage | mW/qubit | 11.2 | 5.6 | 22.3 | $\left(\frac{28.9 - 11.2 + X}{28.9}\right) \cdot \frac{r[W]}{6.84\ [W_{4.5\ K\ equiv}]} \cdot 69{,}520 \cdot \left(6.84\ [W_{4.5\ K\ equiv}]\right)^{0.38} + 151{,}000 \cdot \left(\frac{28.9 - 11.2 + X}{28.9}\right) \cdot \frac{r[W]}{1{,}000}$ | $C_{electricity} \cdot 8{,}760 \cdot 1{,}902 \cdot \left(\frac{28.9 - 11.2 + X}{28.9}\right) \cdot \frac{r[W]}{1{,}000} \cdot \left(1 + \frac{1}{COP_{H2O}}\right)$ |
| Cryocooler W/qubit @ precooling #2 stage | mW/qubit | 14.6 | 7.3 | 29.2 | $\left(\frac{28.9 - 14.6 + X}{28.9}\right) \cdot \frac{r[W]}{6.84\ [W_{4.5\ K\ equiv}]} \cdot 69{,}520 \cdot \left(6.84\ [W_{4.5\ K\ equiv}]\right)^{0.38} + 151{,}000 \cdot \left(\frac{28.9 - 14.6 + X}{28.9}\right) \cdot \frac{r[W]}{1{,}000}$ | $C_{electricity} \cdot 8{,}760 \cdot 1{,}902 \cdot \left(\frac{28.9 - 14.6 + X}{28.9}\right) \cdot \frac{r[W]}{1{,}000} \cdot \left(1 + \frac{1}{COP_{H2O}}\right)$ |

Table 10: Variables and equations used in sensitivity analysis.

Once the present-value life-cycle costs were computed, a series of plots were created assuming an equivalent cooling power at 4.5 K and an overall project lifetime; such plots are presented in Figure 7. If a ten-year lifespan is assumed, it is evident that the largest variation in cost for a liquid helium cryogenic plant (which has a lower baseline present-value life-cycle cost for all scenarios presented in Figure 7 as opposed to distributed cryocoolers) comes from decreasing the cooling requirement on the first precooling stage, followed by increasing the temperature of the first precooling stage.

a.

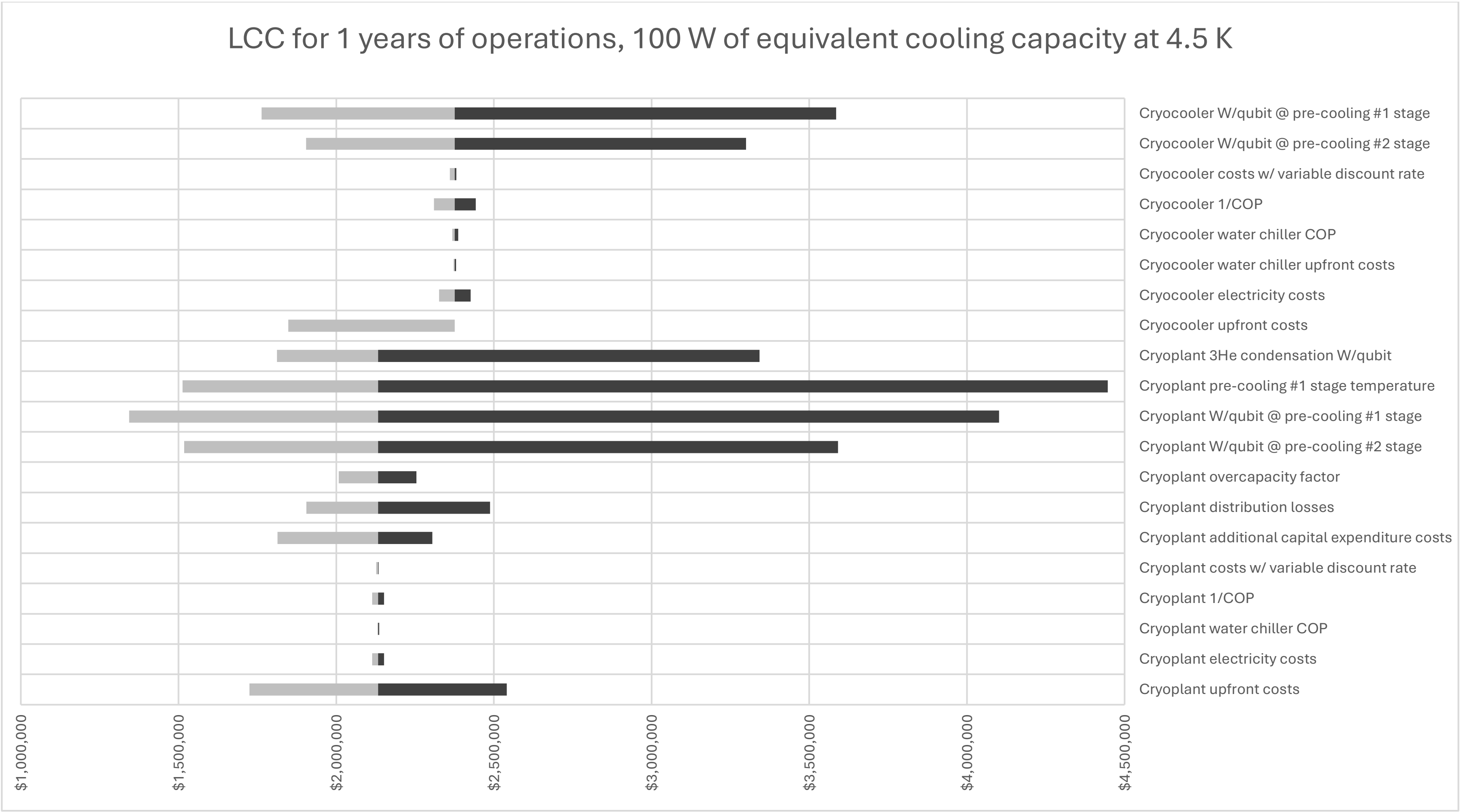

LCC for 1 years of operations, 100 W of equivalent cooling capacity at 4.5 K
Cryocooler W/qubit @ pre-cooling #1 stage
Cryocooler W/qubit @ pre-cooling #2 stage
Cryocooler costs w/ variable discount rate
Cryocooler 1/COP
Cryocooler water chiller COP
Cryocooler water chiller upfront costs
Cryocooler electricity costs
Cryocooler upfront costs
Cryoplant 3He condensation W/qubit
Cryoplant pre-cooling #1 stage temperature
Cryoplant W/qubit @ pre-cooling #1 stage
Cryoplant W/qubit @ pre-cooling #2 stage
Cryoplant overcapacity factor
Cryoplant distribution losses
Cryoplant additional capital expenditure costs
Cryoplant costs w/ variable discount rate
Cryoplant 1/COP
Cryoplant water chiller COP
Cryoplant electricity costs
Cryoplant upfront costs
$1,000,000
$1,500,000
$2,000,000
$2,500,000
$3,000,000
$3,500,000
$4,000,000
$4,500,000

b.

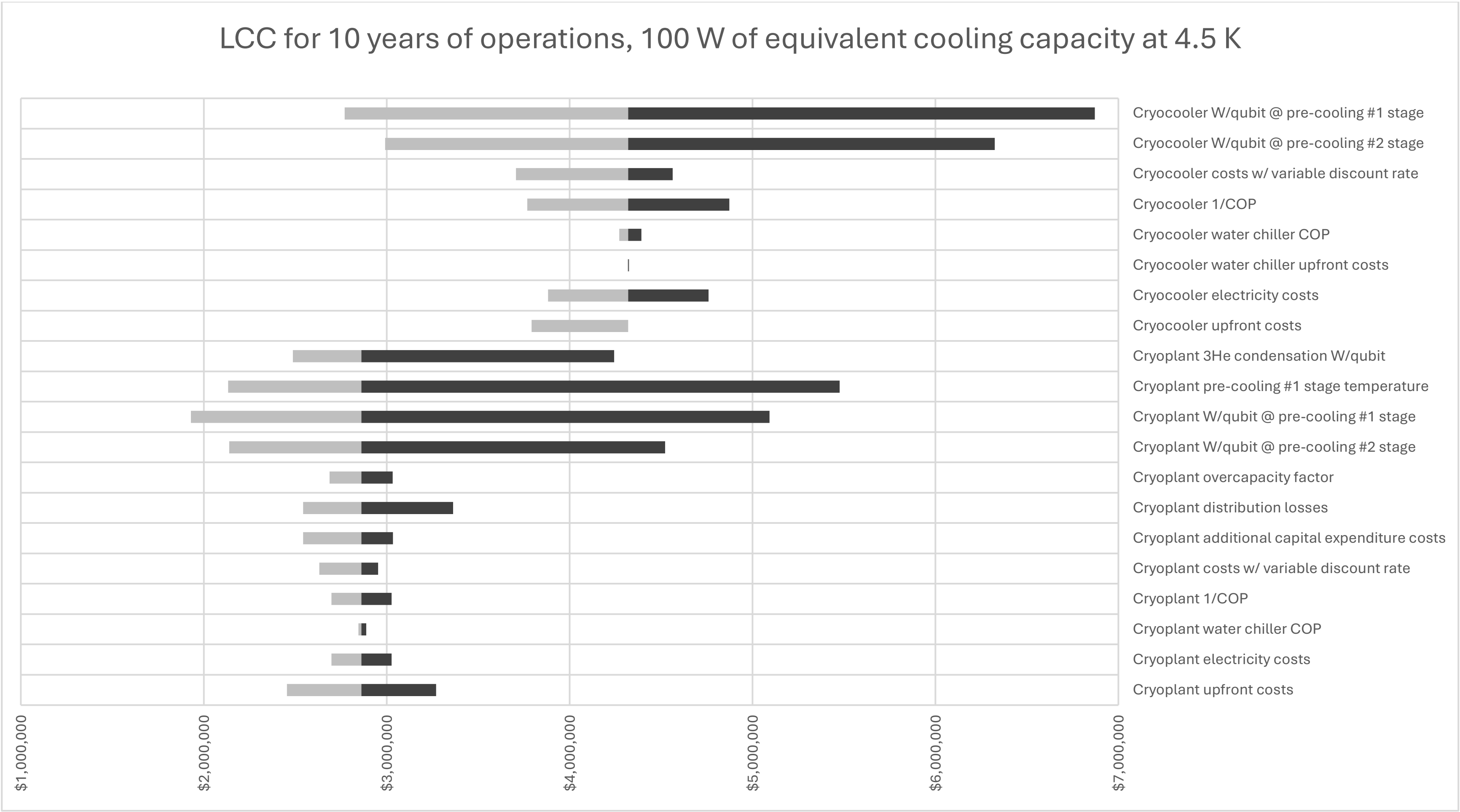

LCC for 10 years of operations, 100 W of equivalent cooling capacity at 4.5 K
Cryocooler W/qubit @ pre-cooling #1 stage
Cryocooler W/qubit @ pre-cooling #2 stage
Cryocooler costs w/ variable discount rate
Cryocooler 1/COP
Cryocooler water chiller COP
Cryocooler water chiller upfront costs
Cryocooler electricity costs
Cryocooler upfront costs
Cryoplant 3He condensation W/qubit
Cryoplant pre-cooling #1 stage temperature
Cryoplant W/qubit @ pre-cooling #1 stage
Cryoplant W/qubit @ pre-cooling #2 stage
Cryoplant overcapacity factor
Cryoplant distribution losses
Cryoplant additional capital expenditure costs
Cryoplant costs w/ variable discount rate
Cryoplant 1/COP
Cryoplant water chiller COP
Cryoplant electricity costs
Cryoplant upfront costs
$1,000,000
$2,000,000
$3,000,000
$4,000,000
$5,000,000
$6,000,000
$7,000,000

c.

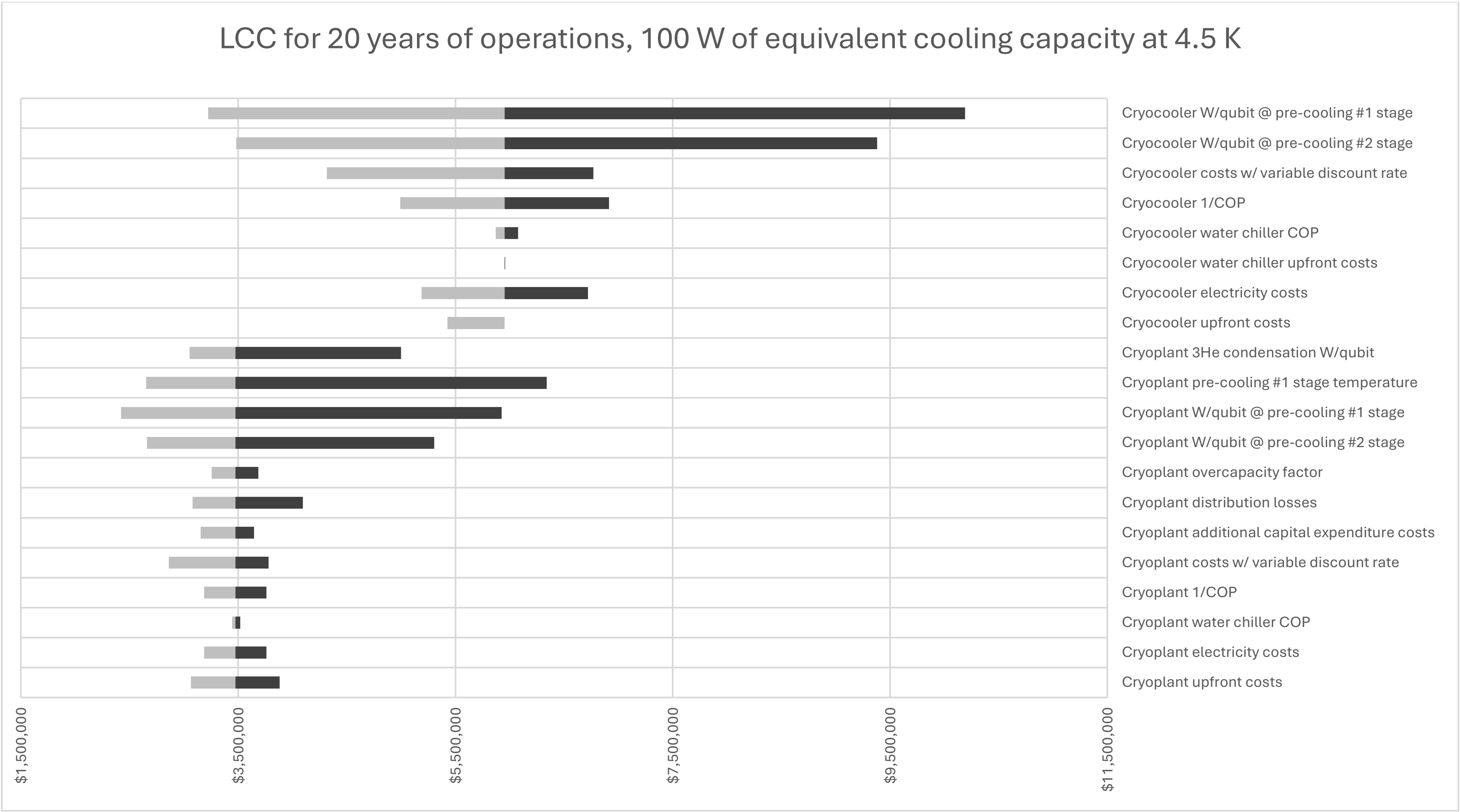

LCC for 20 years of operations, 100 W of equivalent cooling capacity at 4.5 K
Cryocooler W/qubit @ pre-cooling #1 stage
Cryocooler W/qubit @ pre-cooling #2 stage
Cryocooler costs w/ variable discount rate
Cryocooler 1/COP
Cryocooler water chiller COP
Cryocooler water chiller upfront costs
Cryocooler electricity costs
Cryocooler upfront costs
Cryoplant 3He condensation W/qubit
Cryoplant pre-cooling #1 stage temperature
Cryoplant W/qubit @ pre-cooling #1 stage
Cryoplant W/qubit @ pre-cooling #2 stage
Cryoplant overcapacity factor
Cryoplant distribution losses
Cryoplant additional capital expenditure costs
Cryoplant costs w/ variable discount rate
Cryoplant 1/COP
Cryoplant water chiller COP
Cryoplant electricity costs
Cryoplant upfront costs
$1,500,000
$3,500,000
$5,500,000
$7,500,000
$9,500,000
$11,500,000

d.

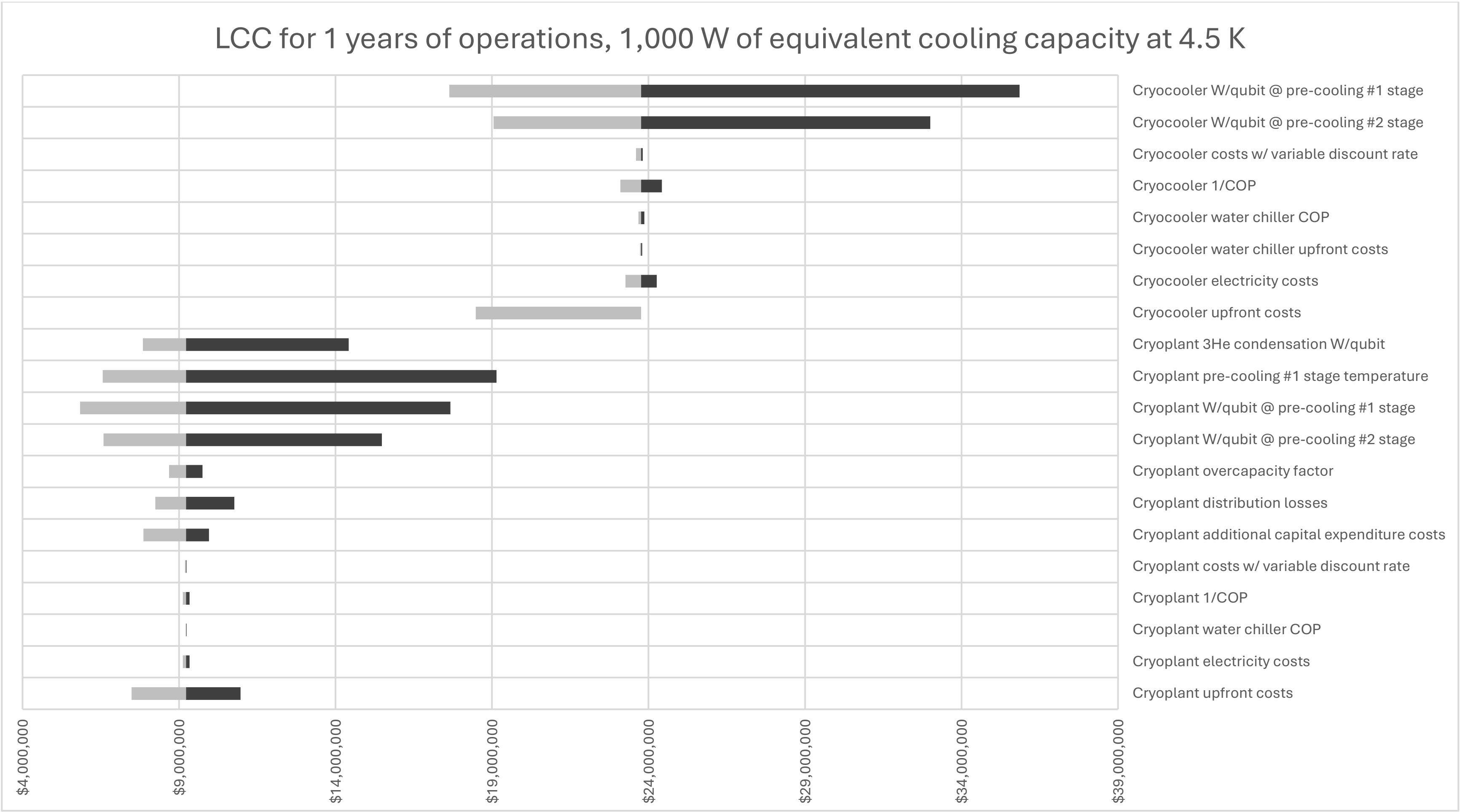

LCC for 1 years of operations, 1,000 W of equivalent cooling capacity at 4.5 K
Cryocooler W/qubit @ pre-cooling #1 stage
Cryocooler W/qubit @ pre-cooling #2 stage
Cryocooler costs w/ variable discount rate
Cryocooler 1/COP
Cryocooler water chiller COP
Cryocooler water chiller upfront costs
Cryocooler electricity costs
Cryocooler upfront costs
Cryoplant 3He condensation W/qubit
Cryoplant pre-cooling #1 stage temperature
Cryoplant W/qubit @ pre-cooling #1 stage
Cryoplant W/qubit @ pre-cooling #2 stage
Cryoplant overcapacity factor
Cryoplant distribution losses
Cryoplant additional capital expenditure costs
Cryoplant costs w/ variable discount rate
Cryoplant 1/COP
Cryoplant water chiller COP
Cryoplant electricity costs
Cryoplant upfront costs
$4,000,000
$9,000,000
$14,000,000
$19,000,000
$24,000,000
$29,000,000
$34,000,000
$39,000,000

e.

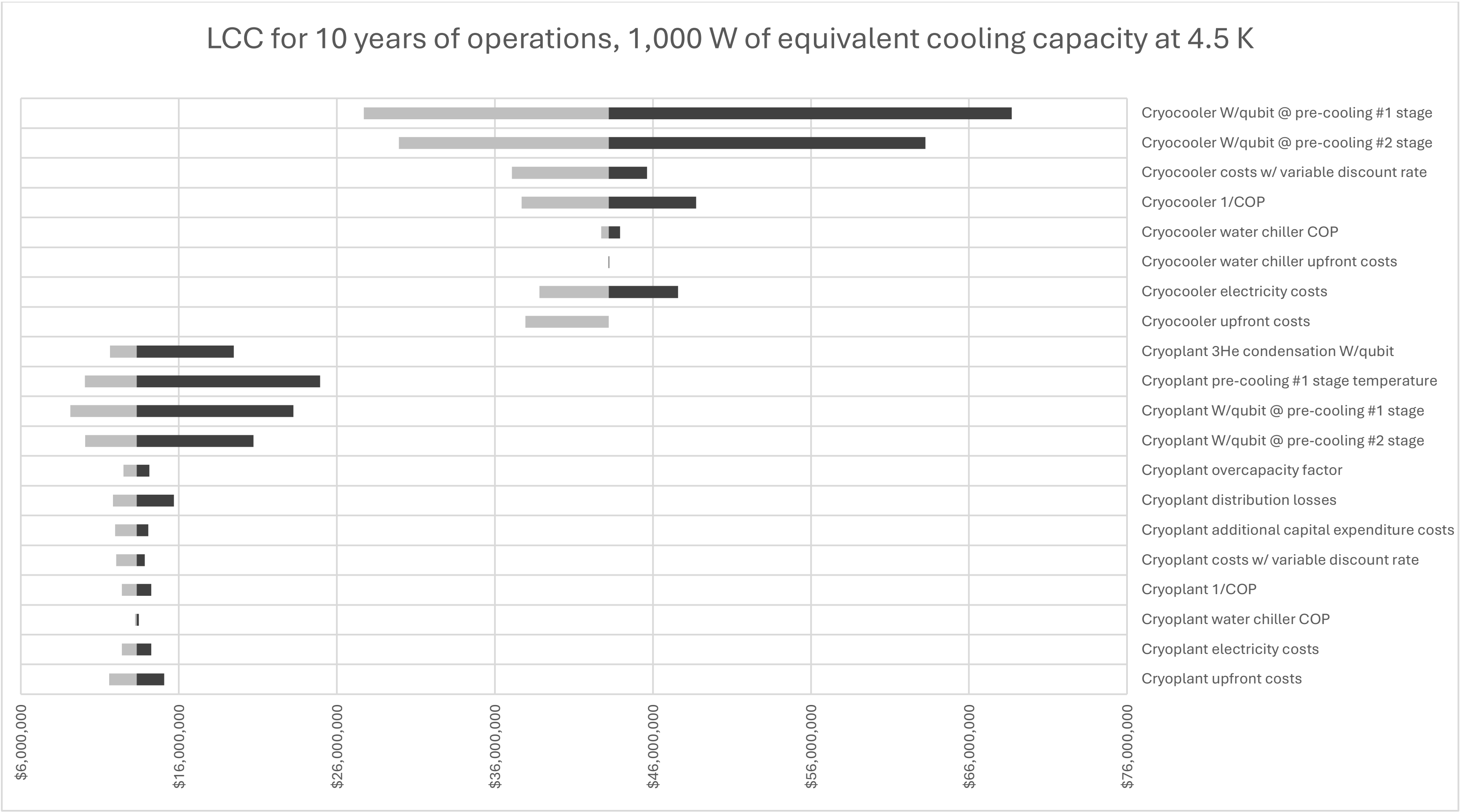

LCC for 10 years of operations, 1,000 W of equivalent cooling capacity at 4.5 K
Cryocooler W/qubit @ pre-cooling #1 stage
Cryocooler W/qubit @ pre-cooling #2 stage
Cryocooler costs w/ variable discount rate
Cryocooler 1/COP
Cryocooler water chiller COP
Cryocooler water chiller upfront costs
Cryocooler electricity costs
Cryocooler upfront costs
Cryoplant 3He condensation W/qubit
Cryoplant pre-cooling #1 stage temperature
Cryoplant W/qubit @ pre-cooling #1 stage
Cryoplant W/qubit @ pre-cooling #2 stage
Cryoplant overcapacity factor
Cryoplant distribution losses
Cryoplant additional capital expenditure costs
Cryoplant costs w/ variable discount rate
Cryoplant 1/COP
Cryoplant water chiller COP
Cryoplant electricity costs
Cryoplant upfront costs
$6,000,000
$16,000,000
$26,000,000
$36,000,000
$46,000,000
$56,000,000
$66,000,000
$76,000,000

f.

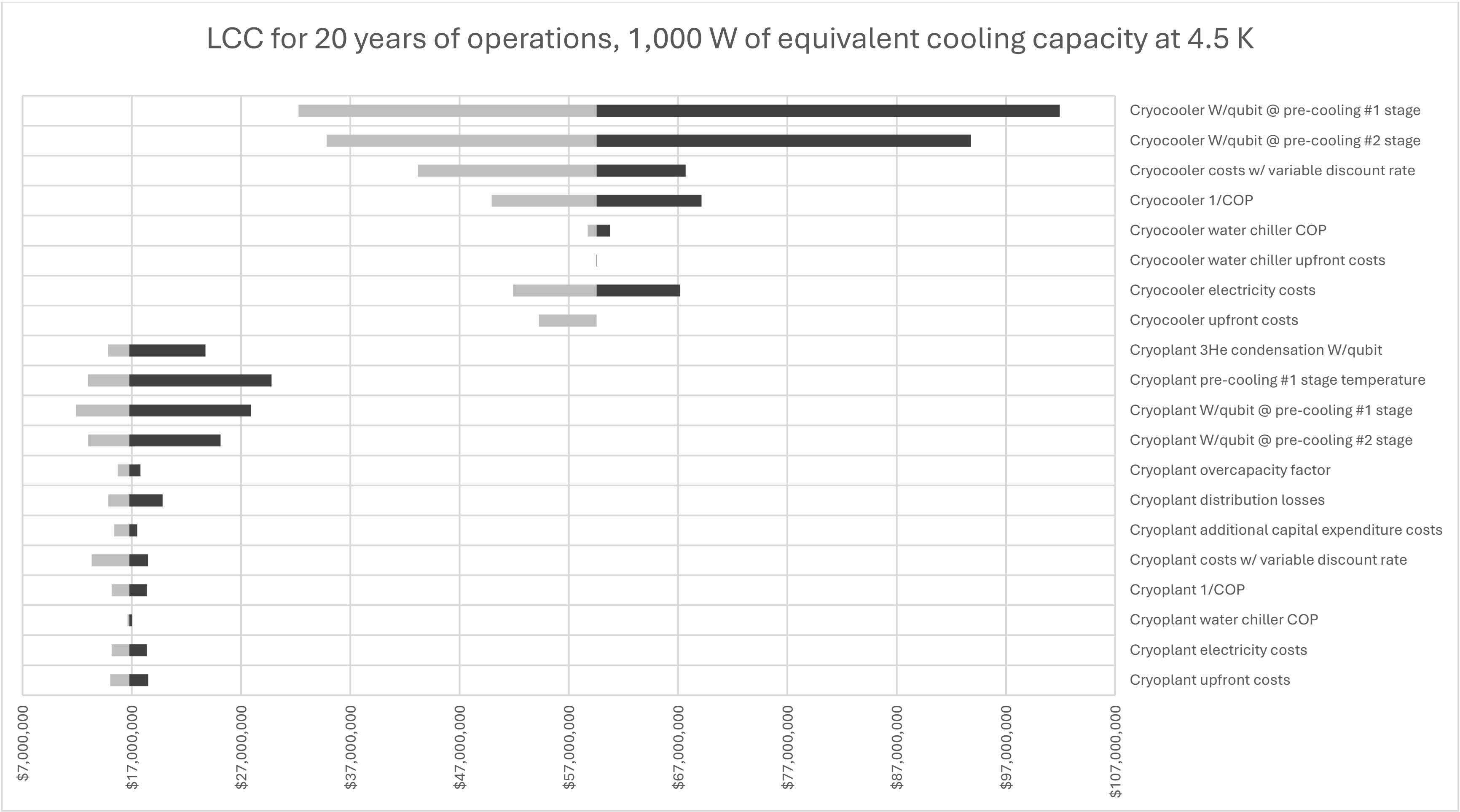

LCC for 20 years of operations, 1,000 W of equivalent cooling capacity at 4.5 K
Cryocooler W/qubit @ pre-cooling #1 stage
Cryocooler W/qubit @ pre-cooling #2 stage
Cryocooler costs w/ variable discount rate
Cryocooler 1/COP
Cryocooler water chiller COP
Cryocooler water chiller upfront costs
Cryocooler electricity costs
Cryocooler upfront costs
Cryoplant 3He condensation W/qubit
Cryoplant pre-cooling #1 stage temperature
Cryoplant W/qubit @ pre-cooling #1 stage
Cryoplant W/qubit @ pre-cooling #2 stage
Cryoplant overcapacity factor
Cryoplant distribution losses
Cryoplant additional capital expenditure costs
Cryoplant costs w/ variable discount rate
Cryoplant 1/COP
Cryoplant water chiller COP
Cryoplant electricity costs
Cryoplant upfront costs
$7,000,000
$17,000,000
$27,000,000
$37,000,000
$47,000,000
$57,000,000
$67,000,000
$77,000,000
$87,000,000
$97,000,000
$107,000,000

g.

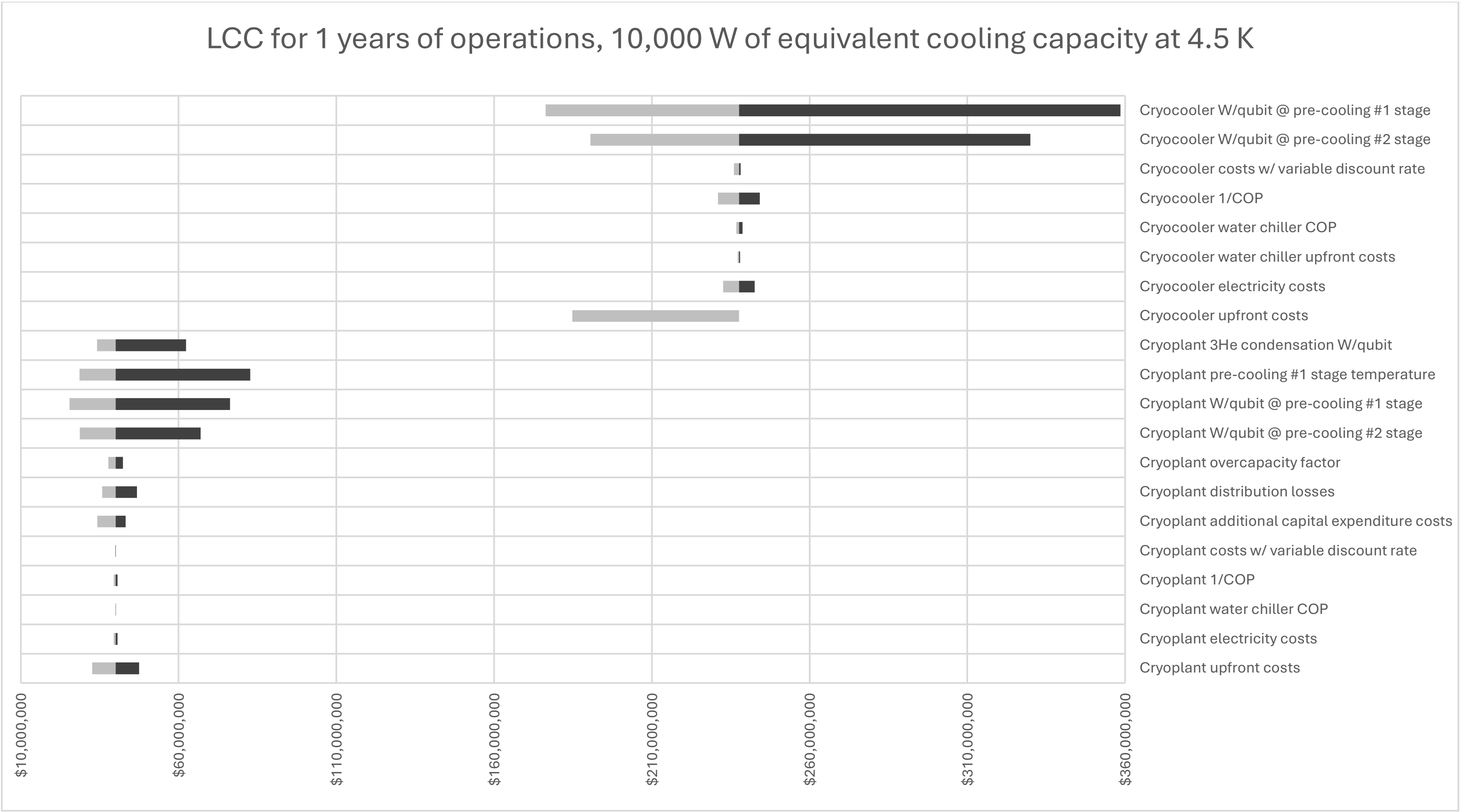

LCC for 1 years of operations, 10,000 W of equivalent cooling capacity at 4.5 K
Cryocooler W/qubit @ pre-cooling #1 stage
Cryocooler W/qubit @ pre-cooling #2 stage
Cryocooler costs w/ variable discount rate
Cryocooler 1/COP
Cryocooler water chiller COP
Cryocooler water chiller upfront costs
Cryocooler electricity costs
Cryocooler upfront costs
Cryoplant 3He condensation W/qubit
Cryoplant pre-cooling #1 stage temperature
Cryoplant W/qubit @ pre-cooling #1 stage
Cryoplant W/qubit @ pre-cooling #2 stage
Cryoplant overcapacity factor
Cryoplant distribution losses
Cryoplant additional capital expenditure costs
Cryoplant costs w/ variable discount rate
Cryoplant 1/COP
Cryoplant water chiller COP
Cryoplant electricity costs
Cryoplant upfront costs
$10,000,000
$60,000,000
$110,000,000
$160,000,000
$210,000,000
$260,000,000
$310,000,000
$360,000,000

h.

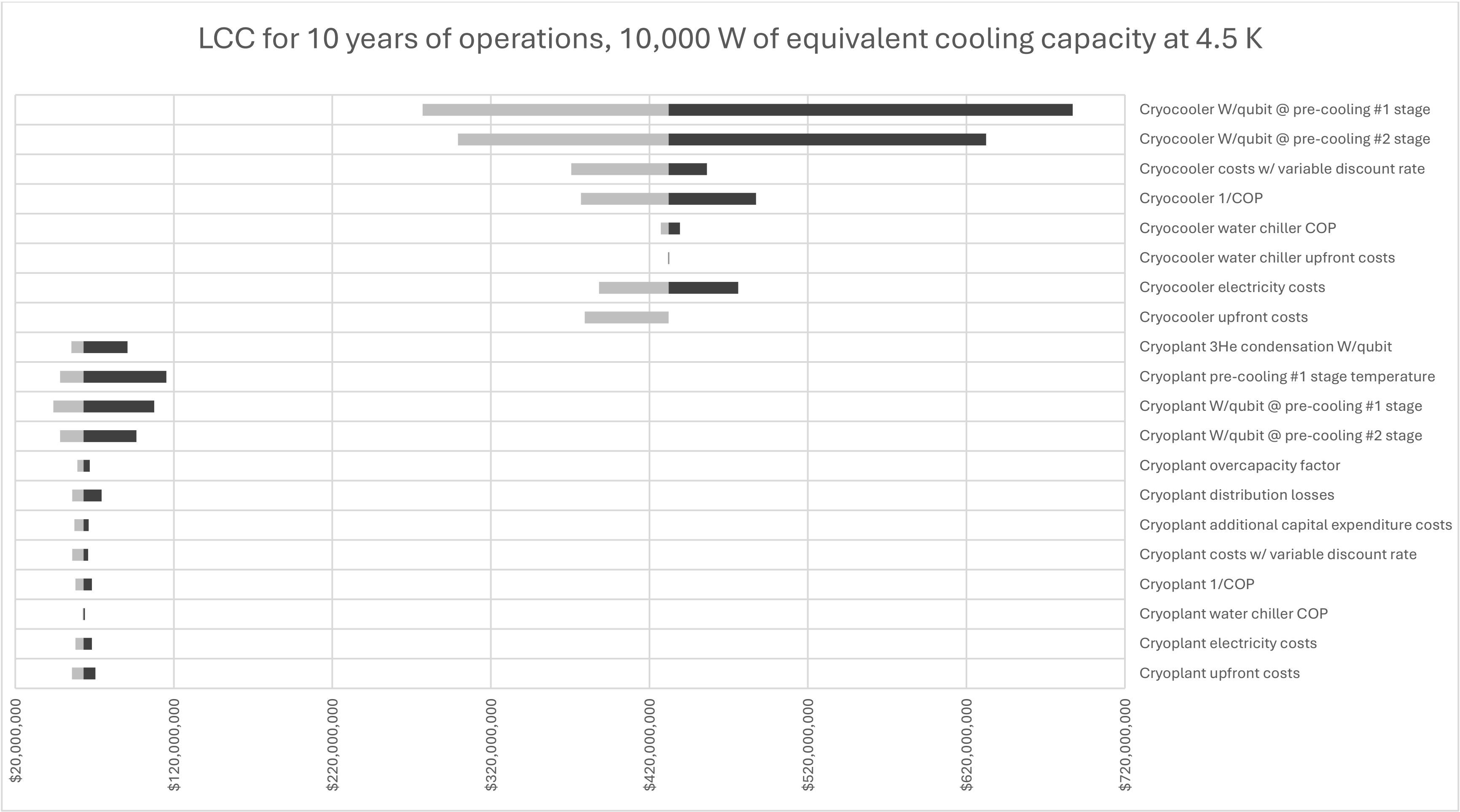

LCC for 10 years of operations, 10,000 W of equivalent cooling capacity at 4.5 K
Cryocooler W/qubit @ pre-cooling #1 stage
Cryocooler W/qubit @ pre-cooling #2 stage
Cryocooler costs w/ variable discount rate
Cryocooler 1/COP
Cryocooler water chiller COP
Cryocooler water chiller upfront costs
Cryocooler electricity costs
Cryocooler upfront costs
Cryoplant 3He condensation W/qubit
Cryoplant pre-cooling #1 stage temperature
Cryoplant W/qubit @ pre-cooling #1 stage
Cryoplant W/qubit @ pre-cooling #2 stage
Cryoplant overcapacity factor
Cryoplant distribution losses
Cryoplant additional capital expenditure costs
Cryoplant costs w/ variable discount rate
Cryoplant 1/COP
Cryoplant water chiller COP
Cryoplant electricity costs
Cryoplant upfront costs
$20,000,000
$120,000,000
$220,000,000
$320,000,000
$420,000,000
$520,000,000
$620,000,000
$720,000,000

i.

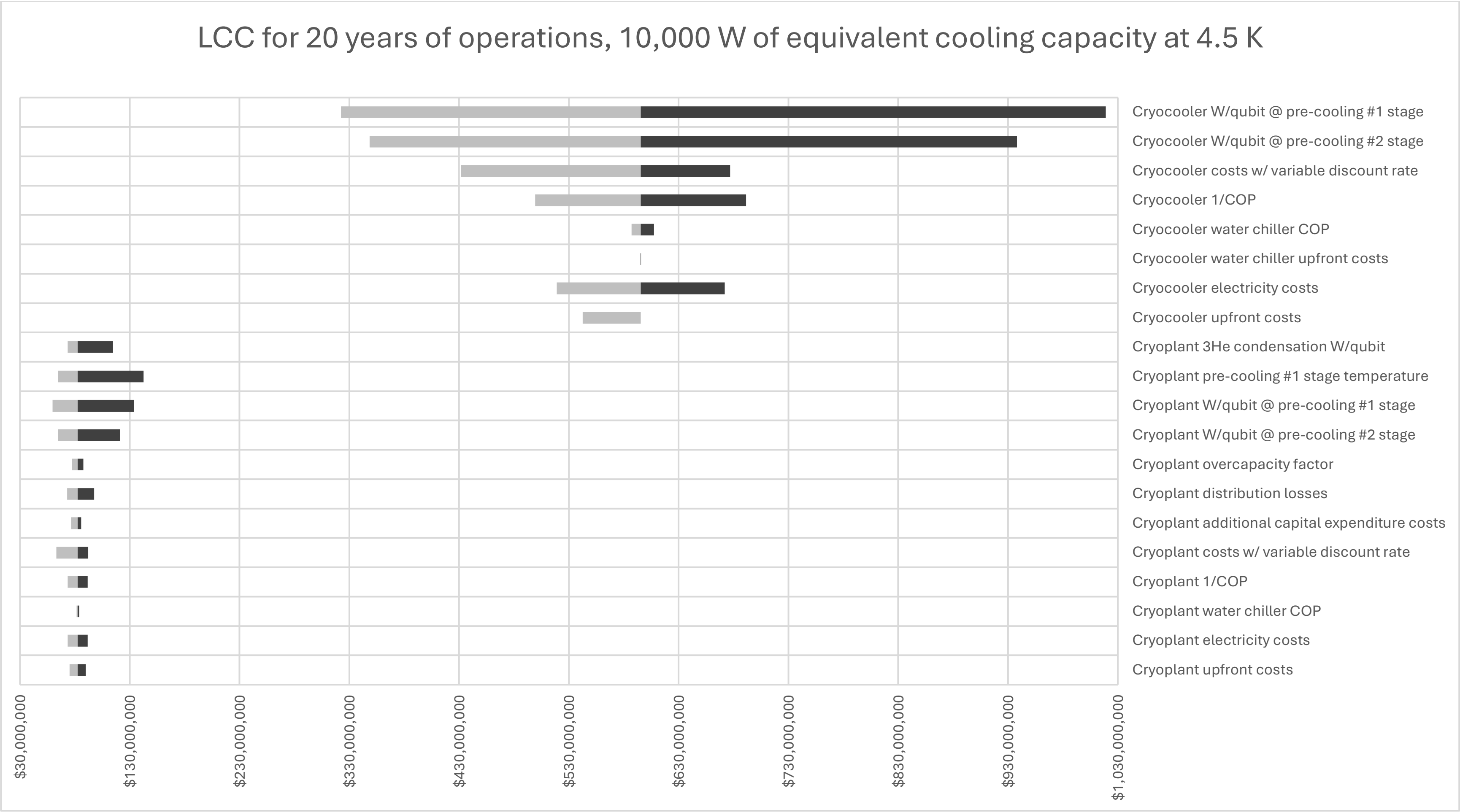

Figure 7: Sensitivity analysis results.

# Appendix 7. Potential Sources of Efficiency Improvement for Liquid Helium Cryogenic Plants

The single best way to increase refrigeration efficiency is to use the highest possible cooling stage temperatures while minimizing the respective heat loads on any such cooling stages [123]. Reducing cooling stage heat loads can be partially achieved by utilizing the most efficient thermal insulation at cryogenic temperatures as economically feasible, given that even modest improvements in low-temperature insulation for medium to large-scale systems will have a “considerable effect” [242] on overall process efficiency. Indeed, [242] further emphasizes: “it always makes [sic] sense to invest in [sic] efficient thermal insulation” for a helium cryogenic system utilizing the modified Claude cycle.

Another promising opportunity for increasing the efficiency of modified Claude cycle systems lies in the warm compression system. In modern small to large-scale helium cryogenic plants, oil-injected twin rotary screw compressors are used almost exclusively due to their ability to handle large volumetric flow rates at high pressure ratios while providing continuous and stable operation [56] with near-isothermal compression characteristics [243]. Their specific costs are relatively low[111] due to mass manufacturing for applications in conventional refrigeration and air conditioning systems, amongst others[112] [242]. The main drawback of such compressors are their generally poor isothermal efficiencies, which typically range from 45 to 60% [51,56,242,244–246]. Because of this, oil-injected twin rotary screw compressors generally yield the vast majority of efficiency losses in helium cryogenic plants, up to even 66% of total system losses [170]. Nonetheless, this style of compressor, specifically with oil-injection, is widely preferred over “dry” models because of the oil’s ability to serve at least three important functions: lubricating internal components for maximum reliability and lifespan, providing hydraulic sealing (minimizing the internal leakage of highly diffuse helium gas [56]), and facilitating the removal of the heat of compression from within the compressor[113] [242]. However, the use of oil has the drawback of introducing specific efficiency loss mechanisms, such as rotor tip viscous dissipation losses attributed to the shearing forces acting on the oil between the rotor tip and the inner compressor housing surfaces [247]. Further, this oil needs to be removed from the helium process stream to approximately the 0.01 ppm level [244,248–250] with a capital-intensive oil removal system.

Some of these drawbacks can be overcome, however, with alternate compression technologies. In terms of improving efficiency, pursuing the sometimes more efficient, albeit significantly more maintenance and capital-intensive reciprocating compressor technology [242,251,252] is an initial option to consider. However, a more promising choice may involve using helium-specific staged centrifugal compressors featuring inter-coolers and an after-cooler [51,253]. Such helium-specific centrifugal compressors can have isothermal efficiencies between 70 and 76% [242] or higher per stage, however, an important caveat exists: the obtainable pressure ratio per stage in such compressors is generally very small, even on the order of just 1.06 to 1.08 [242]. This necessitates a generally cost-prohibitive number of centrifugal compression stages for a useful helium compressor in a modified Claude cycle system, but there are two potential solutions which may be able to alleviate this shortcoming. The first of these involves performing the

[111] Regardless, such compressors are typically the most cost-intensive components of a helium cryogenic plant, accounting from 20 to 33% of the total capital costs [242].

[112] Oil-injected twin rotary screw compressors utilized in helium cryogenic plants are commonly “tuned” from standard offerings, primarily to minimize compressor housing leaks and to ensure that helium-suitable oils can be used [242].

[113] In such compressors, oil-to-helium mass ratios are typically on the order of 30:1 to 45:1 [51,244].

compression at lower temperatures[114].  For example, in [254], a combination of a chemical heat pump and an ammonia refrigerator were used to precool the compressor suction gas to 235 K, which decreased the compressor power consumption by 11%.  Further, in [244,253,255], the possibility of performing the compression at liquid nitrogen temperatures was discussed.  Near 300 K, every reduction of 3 K to the inlet temperature of the compressor results in an energy savings of roughly 1% [242], whereas near 80 K, specific liquefaction power can be reduced by up a staggering 50% if liquid nitrogen precooling is employed [242].  Two additional benefits of compressing at this temperature with a staged centrifugal compressor system such as [255] include firstly that the number of required centrifugal compression stages is substantially reduced, and secondly, that neither oil nor the capital-intensive oil removal system are necessary.  The other potential solution to overcoming the high number of centrifugal compression stages for a useful helium compressor is to use a mixed refrigerant cycle with helium as one of the components.  This, amongst other things would increase the density of the working fluid and lower its specific gas constant thereby lowering the power requirements its compression [123,256].  Both aforementioned potential solutions can be pursued simultaneously

Two final recommendations for modified Claude cycle efficiency improvement include firstly, the use of multi-expanders [257–259] with intermediate process gas pressure(s) [242,257,258], and secondly, the pursuit of further improvements in expander efficiency, given that such improvements lead to reduced cycle pressures, which in turn, reduces the power consumption of the cycle[115] [257].  Regardless whether or not any of the efficiency improvement recommendations given herein are pursued, the proper matching of compressor(s) to a given helium cryogenic system is of critical importance to overall system efficiency [243].

[114] This approach can potentially work for oil-injected twin rotary screw compressors as well (e.g. [254]), however, only to a certain point, due to the tendency of oil’s viscosity to increase with lower temperature, which results in additional required compressor power, amongst other things.

[115] Note that per [253], higher efficiencies should be sought for all expanders irrespective of their operating temperatures.